\documentclass[sigconf,nonacm]{acmart}

\setcopyright{none}
\acmDOI{}
\acmISBN{}
\usepackage{booktabs}
\usepackage{tabularx}
\usepackage{pdflscape}
\usepackage{longtable}
\usepackage{balance}
\usepackage{placeins}
\usepackage{tikz}
\usepackage{pifont}
\usetikzlibrary{arrows.meta,positioning,fit}

\makeatletter
\@ACM@balancefalse
\makeatother

\definecolor{intentaccent}{HTML}{287DAE}
\definecolor{useaccent}{HTML}{A0445E}
\definecolor{systemaccent}{HTML}{5F6B78}
\definecolor{roleaccent}{HTML}{6B4FA1}
\definecolor{formaccent}{HTML}{197A74}
\definecolor{capaccent}{HTML}{B35A16}

\newcommand{\roleterm}[1]{\textbf{#1}}
\newcommand{\formterm}[1]{\textbf{#1}}
\newcommand{\capterm}[1]{\textbf{#1}}
\newcommand{\taxgloss}[1]{\par{\normalfont\color{black!72}\fontsize{6.2}{6.7}\selectfont #1}}

\tikzset{
  pics/roleicon/.style={code={
    \path[use as bounding box] (-.13,-.13) rectangle (.13,.13);
    \draw[pic actions,line join=round]
      (-.115,-.085) -- (.035,-.085) -- (.115,0) --
      (.035,.085) -- (-.115,.085) -- cycle;
    \draw[pic actions] (.033,0) circle (.023);
  }},
  pics/formicon/.style={code={
    \path[use as bounding box] (-.13,-.13) rectangle (.13,.13);
    \draw[pic actions,line join=round]
      (-.105,.025) rectangle (-.025,.105);
    \draw[pic actions,line join=round]
      (.025,.025) rectangle (.105,.105);
    \draw[pic actions,line join=round]
      (-.105,-.105) rectangle (-.025,-.025);
    \draw[pic actions,line join=round]
      (.025,-.105) rectangle (.105,-.025);
  }},
  pics/capicon/.style={code={
    \path[use as bounding box] (-.13,-.13) rectangle (.13,.13);
    \draw[pic actions,line join=round]
      (.028,.12) -- (-.09,-.013) -- (-.014,-.013) --
      (-.028,-.12) -- (.09,.025) -- (.014,.025) -- cycle;
  }}
}
\newcommand{\roleiconmark}{\tikz[baseline=-.52ex]{\pic[draw=roleaccent!90!black,line width=.44pt] {roleicon};}}
\newcommand{\formiconmark}{\tikz[baseline=-.52ex]{\pic[draw=formaccent!90!black,line width=.44pt] {formicon};}}
\newcommand{\capiconmark}{\tikz[baseline=-.52ex]{\pic[draw=capaccent!90!black,line width=.44pt] {capicon};}}

\newcommand{\representationprofile}[3][Representation profile]{%
  \begingroup
  \fontsize{6.3}{7.0}\selectfont
  \setlength{\tabcolsep}{0pt}%
  \renewcommand{\arraystretch}{1}%
  \begin{tabular}{@{}c@{\hspace{.9mm}}l@{\hspace{1.25mm}}l@{}}
    \multicolumn{3}{@{}l@{}}{{\color{black!72}\bfseries #1}}\\[.3pt]
    \roleiconmark & {\color{roleaccent!92!black}\bfseries Role:} & #2\\[.3pt]
    \formiconmark & {\color{formaccent!92!black}\bfseries Form:} & #3
  \end{tabular}%
  \endgroup
}
\newcommand{\systemcapability}[1]{%
  \begingroup\fontsize{6.3}{7.0}\selectfont
  \capiconmark\hspace{.7mm}%
  {\color{capaccent!92!black}\bfseries System capability:}\hspace{1.25mm}#1%
  \endgroup
}

\DeclareRobustCommand{\sys}[1]{\textsf{#1}}

\title[What Becomes of Intent?]{\texorpdfstring{What Becomes of Intent?\\
Lifecycles and Representations in Human--AI Interaction}
{What Becomes of Intent? Lifecycles and Representations in Human--AI Interaction}}

\author{Yun Wang}
\affiliation{%
  \institution{Microsoft Research Asia}
  \city{Hong Kong}
  \country{China}
}

\author{Junze Li}
\authornote{Junze Li contributed to this work during an internship at Microsoft Research Asia.}
\affiliation{%
  \institution{HKUST}
  \city{Hong Kong}
  \country{China}
}

\author{Yan Lu}
\affiliation{%
  \institution{Microsoft Research Asia}
  \city{Beijing}
  \country{China}
}

\begin{abstract}
An AI system may forget a preference that still matters or keep applying one that no longer fits. To understand how intent is represented and reused, we analyze 241 records of AI systems and interaction probes from academic publications. We identify seven lifecycle dimensions and four cumulative reaches. Our analysis finds a bottleneck in documented continuation across task boundaries. Over half the records (143/241) describe how users can revisit an intent representation across actions to reason about a task. Of these, only 14 (9.8\%) establish that the same representation continues to shape later work while remaining open to user revision or withdrawal. Ten of the 14 lack evidence that the system tracks where intent came from or how it changed. Our vocabulary distinguishes semantic roles, structural forms, and operational capabilities. A system can represent a plan without executing it or encode a constraint without enforcing it. Six cases illustrate why editability and reuse need separate evidence. The policy cases distinguish the ability to test a proposal from the authority to adopt a rule based on it. We discuss how interfaces can help users trace a result to an earlier commitment, correct the result, or prevent further reuse.

\end{abstract}

\ccsdesc[500]{Human-centered computing~HCI theory, concepts and models}
\ccsdesc[300]{Human-centered computing~Interaction design theory, concepts and paradigms}

\begin{document}
\begin{teaserfigure}
\centering
\begingroup\rmfamily%
\definecolor{caseink}{HTML}{181818}%
\definecolor{bodyink}{HTML}{303030}%
\definecolor{quietink}{HTML}{555555}%
\definecolor{uiink}{HTML}{222225}%
\definecolor{intentaccent}{HTML}{287DAE}%
\definecolor{useaccent}{HTML}{A34482}%
\definecolor{portraitAccent}{HTML}{A9600C}%
\colorlet{lifeaccent}{intentaccent!63!black}%
\colorlet{ruledeep}{intentaccent!79!black}%
\colorlet{resultdeep}{useaccent!78!black}%
\newcommand{\uifamily}{\fontfamily{phv}\selectfont}%
\definecolor{annahair}{HTML}{795449}
\definecolor{annahairline}{HTML}{584139}
\definecolor{annahighlight}{HTML}{B78A72}
\definecolor{annaskin}{HTML}{F9DDC4}
\definecolor{annaskinline}{HTML}{AD806B}
\definecolor{annacheek}{HTML}{EFB3A3}
\definecolor{annaaccent}{HTML}{E98D7C}
\definecolor{annashirt}{HTML}{B29ACE}
\definecolor{annashirtline}{HTML}{76608F}
\definecolor{annacollar}{HTML}{FFF8EF}
\definecolor{annaink}{HTML}{4B3832}
\newcommand{\caseperson}[2][1]{%
  \begin{scope}[line width=.48pt,line cap=round,line join=round]
    \ifnum#2=0\def\annatilt{-5}\else\def\annatilt{9}\fi
    \begin{scope}[shift={(0,-.25)},xscale=.82,yscale=.62,shift={(0,.25)}]
    \path[fill=annashirt,draw=annashirtline]
      (-.36,-.83) -- (-.34,-.61)
      .. controls (-.32,-.43) and (-.18,-.35) .. (-.08,-.35)
      -- (.08,-.35)
      .. controls (.18,-.35) and (.32,-.43) .. (.34,-.61)
      -- (.36,-.83) -- cycle;
    \path[fill=annaskin,draw=annaskinline]
      (-.085,-.19) -- (-.085,-.36)
      .. controls (-.04,-.41) and (.04,-.41) .. (.085,-.36)
      -- (.085,-.19) -- cycle;
    \path[fill=annacollar,draw=annashirtline,line width=.38pt]
      (-.10,-.34) -- (0,-.405) -- (-.105,-.50) -- (-.19,-.39) -- cycle;
    \path[fill=annacollar,draw=annashirtline,line width=.38pt]
      (.10,-.34) -- (0,-.405) -- (.105,-.50) -- (.19,-.39) -- cycle;
    \draw[annashirtline!65,line width=.38pt] (-.23,-.59) -- (-.24,-.81);
    \fill[annacollar] (0,-.59) circle (.020);
    \fill[annacollar] (0,-.73) circle (.018);
    \end{scope}
    \begin{scope}[rotate around={\annatilt:(0,-.10)}]
    \path[fill=annahair,draw=annahairline]
      (-.35,.12)
      .. controls (-.41,.43) and (-.25,.63) .. (.015,.62)
      .. controls (.29,.64) and (.41,.42) .. (.37,.13)
      -- (.38,-.12)
      .. controls (.40,-.30) and (.31,-.37) .. (.17,-.34)
      -- (.045,-.30) -- (-.17,-.34)
      .. controls (-.34,-.37) and (-.43,-.23) .. (-.39,-.09)
      -- cycle;
    \path[fill=annaskin,draw=annaskinline]
      (-.305,.15)
      .. controls (-.40,.19) and (-.39,.015) .. (-.295,.015);
    \path[fill=annaskin,draw=annaskinline]
      (.305,.15)
      .. controls (.40,.19) and (.39,.015) .. (.295,.015);
    \path[fill=annaskin,draw=annaskinline]
      (-.305,.29)
      .. controls (-.29,.47) and (.25,.49) .. (.305,.28)
      -- (.305,.055)
      .. controls (.305,-.13) and (.17,-.25) .. (0,-.25)
      .. controls (-.17,-.25) and (-.305,-.13) .. (-.305,.055)
      -- cycle;
    \path[fill=annahair,draw=annahairline]
      (-.36,.13)
      .. controls (-.40,.40) and (-.25,.62) .. (.015,.61)
      .. controls (.075,.615) and (.12,.59) .. (.15,.545)
      .. controls (.10,.36) and (-.09,.285) .. (-.235,.215)
      .. controls (-.28,.10) and (-.26,-.13) .. (-.22,-.25)
      .. controls (-.35,-.27) and (-.405,-.16) .. (-.365,-.02)
      -- cycle;
    \path[fill=annahair,draw=annahairline]
      (.15,.545)
      .. controls (.27,.565) and (.40,.42) .. (.35,.20)
      .. controls (.326,.135) and (.306,.085) .. (.303,.025)
      -- (.277,.095)
      .. controls (.30,.26) and (.20,.35) .. (.15,.545) -- cycle;
    \draw[annahighlight,line width=.56pt]
      (-.265,.395) .. controls (-.20,.495) and (-.07,.525) .. (.028,.525);
    \draw[annahighlight,line width=.42pt]
      (-.324,.11) .. controls (-.34,-.05) and (-.335,-.13) .. (-.30,-.19);
    \begin{scope}[shift={(.306,.292)},rotate=-30]
      \path[fill=annaaccent,draw=annahairline,line width=.28pt,rounded corners=.35pt]
        (-.074,-.020) rectangle (.074,.020);
      \draw[annaaccent!35!white,line width=.32pt] (-.048,.005) -- (.042,.005);
    \end{scope}
    \fill[annacheek] (-.205,-.055) ellipse [x radius=.057,y radius=.025];
    \fill[annacheek] (.205,-.055) ellipse [x radius=.057,y radius=.025];
    \ifnum#2=0
      \fill[annaink] (-.096,.092) ellipse [x radius=.031,y radius=.045];
      \fill[annaink] (.130,.092) ellipse [x radius=.031,y radius=.045];
      \fill[white] (-.104,.107) circle (.009);
      \fill[white] (.122,.107) circle (.009);
      \draw[annahairline,line width=.42pt]
        (-.15,.19) .. controls (-.12,.215) and (-.085,.215) .. (-.059,.198);
      \draw[annahairline,line width=.42pt]
        (.082,.205) .. controls (.12,.220) and (.15,.21) .. (.177,.19);
      \path[fill=annaink,draw=annaink,line width=.30pt]
        (-.073,-.066) .. controls (-.022,-.085) and (.035,-.084) .. (.083,-.054)
        .. controls (.059,-.168) and (-.047,-.172) .. (-.073,-.066) -- cycle;
      \path[fill=annaaccent,draw=none]
        (-.032,-.131) .. controls (.003,-.102) and (.038,-.111) .. (.047,-.132)
        .. controls (.017,-.156) and (-.008,-.158) .. (-.032,-.131) -- cycle;
    \else
      \fill[annaink] (-.137,.119) ellipse [x radius=.029,y radius=.042];
      \fill[annaink] (.089,.119) ellipse [x radius=.029,y radius=.042];
      \fill[white] (-.145,.134) circle (.009);
      \fill[white] (.081,.134) circle (.009);
      \draw[annahairline,line width=.43pt]
        (-.19,.218) .. controls (-.16,.254) and (-.11,.255) .. (-.082,.236);
      \draw[annahairline,line width=.43pt]
        (.061,.209) .. controls (.09,.214) and (.13,.213) .. (.153,.200);
      \draw[annaink,line width=.49pt] (-.020,-.109)
        .. controls (.012,-.119) and (.038,-.112) .. (.064,-.091);
    \fi
    \end{scope}
    \ifnum#1=1
    \begin{scope}[shift={(0,-.25)},xscale=.82,yscale=.62,shift={(0,.25)}]
    \ifnum#2=0
      \path[fill=annashirt,draw=annashirtline]
        (.215,-.49)
        .. controls (.28,-.49) and (.29,-.61) .. (.32,-.63)
        -- (.405,-.515) -- (.493,-.567)
        .. controls (.43,-.78) and (.28,-.79) .. (.218,-.67);
      \path[fill=annaskin,draw=annaskinline,line width=.43pt]
        (.407,-.524) -- (.423,-.473)
        .. controls (.395,-.447) and (.37,-.426) .. (.369,-.402)
        .. controls (.369,-.374) and (.397,-.379) .. (.414,-.400)
        -- (.450,-.431) -- (.544,-.419)
        .. controls (.585,-.414) and (.585,-.448) .. (.550,-.463)
        -- (.493,-.480) -- (.485,-.559) -- cycle;
    \else
      \path[fill=annashirt,draw=annashirtline]
        (.21,-.50)
        .. controls (.29,-.48) and (.37,-.59) .. (.32,-.72)
        .. controls (.28,-.80) and (.16,-.80) .. (.105,-.724)
        -- (.156,-.602) -- cycle;
      \path[fill=annaskin,draw=annaskinline,line width=.43pt]
        (.166,-.656)
        .. controls (.245,-.631) and (.288,-.557) .. (.253,-.487)
        -- (.172,-.346) -- (.133,-.232)
        .. controls (.121,-.195) and (.087,-.201) .. (.093,-.239)
        -- (.105,-.326) -- (.072,-.294)
        .. controls (.045,-.270) and (.025,-.296) .. (.049,-.323)
        -- (.124,-.422) -- (.145,-.530) -- (.108,-.610) -- cycle;
      \draw[annaskinline,line width=.30pt] (.11,-.33) -- (.147,-.365);
    \fi
    \end{scope}
    \fi
  \end{scope}%
}%
\newcommand{\reachstateglyph}{%
  \path[draw=lifeaccent,fill=white,line width=.55pt,rounded corners=.45pt]
    (-.44,-.30) rectangle (.44,.30);
  \draw[intentaccent,line width=1pt] (-.31,.18) -- (.28,.18);
  \draw[black!53,line width=.6pt] (-.31,.015) -- (-.13,.015);
  \draw[black!65,line width=.6pt] (.015,.015) -- (.31,.015);
  \draw[black!53,line width=.6pt] (-.31,-.15) -- (-.13,-.15);
  \draw[black!65,line width=.6pt] (.015,-.15) -- (.31,-.15);
}%
\newcommand{\reachpencilglyph}{%
  \path[draw=black!72,fill=white,line width=.55pt,line join=round]
    (-.22,-.23) -- (-.15,-.03) -- (.18,.30) -- (.32,.16)
    -- (-.01,-.17) -- cycle;
  \draw[black!60,line width=.45pt] (-.15,-.03) -- (-.01,-.17);
  \draw[black!60,line width=.45pt] (.12,.24) -- (.26,.10);
  \path[fill=black!68,draw=none] (-.22,-.23) -- (-.19,-.145) -- (-.135,-.20) -- cycle;
}%
\tikzset{
  panelTitle/.style={font=\fontsize{8.0}{9.2}\selectfont\bfseries,text=caseink},
  uiQuote/.style={font=\uifamily\fontsize{6.6}{7.8}\selectfont,text=uiink,align=left},
  panelAside/.style={font=\fontsize{6.7}{7.7}\selectfont,text=quietink},
  panelGroup/.style={font=\fontsize{7.45}{8.5}\selectfont\bfseries,anchor=west},
  pics/meetingCalendar/.style={code={
    \draw[pic actions,rounded corners=.6pt] (-.17,-.15) rectangle (.17,.14);
    \draw[pic actions] (-.17,.045) -- (.17,.045);
    \draw[pic actions,line cap=round] (-.09,.10) -- (-.09,.205);
    \draw[pic actions,line cap=round] (.09,.10) -- (.09,.205);
    \fill[black!65] (-.085,-.045) circle (.013);
    \fill[black!65] (.010,-.045) circle (.013);
    \fill[black!65] (.090,-.045) circle (.013);
  }},
}%
\newcommand{\casecard}[5][white]{%
  \path[fill=black!2,draw=none,rounded corners=3.5pt]
    ({#2-.025},{#3-.055}) rectangle ({#4+.035},{#5-.005});
  \path[fill=black!4,draw=none,rounded corners=3.1pt]
    ({#2+.012},{#3-.031}) rectangle ({#4+.018},{#5-.025});
  \path[fill=#1,draw=black!18,line width=.40pt,rounded corners=2.8pt]
    (#2,#3) rectangle (#4,#5);
}%
\newcommand{\uibutton}[4]{%
  \path[fill=black!2,draw=black!21,line width=.35pt,rounded corners=2.5pt]
    (#1,#2) rectangle (#3,#4);
}%
\newcommand{\systemrail}[5]{%
  \path[fill=#1!5,draw=none] (#2,#3) rectangle (#4,#5);
  \draw[#1!40,line width=.55pt] (#2,#5) -- (#4,#5);
  \draw[#1!25,line width=.4pt] (#2,#3) -- (#4,#3);
  \draw[#1,line width=1.6pt,line cap=round]
    ({#2+.075},{#3+.105}) -- ({#2+.075},{#5-.105});
}%
\tikzset{
  phaseTitle/.style={font=\fontsize{7.55}{8.6}\selectfont\bfseries,anchor=west},
  boundaryLabel/.style={font=\fontsize{7.25}{7.75}\selectfont\bfseries,text=caseink,align=center},
  pathStep/.style={font=\uifamily\fontsize{7.65}{8.6}\selectfont\bfseries,text=caseink,anchor=west},
  pathTime/.style={font=\uifamily\fontsize{6.7}{7.6}\selectfont,text=quietink,anchor=west},
  pathGroup/.style={font=\fontsize{7.3}{8.25}\selectfont\bfseries,anchor=west},
  pathUI/.style={font=\uifamily\fontsize{6.9}{7.95}\selectfont,anchor=west,text=bodyink},
  pathUItitle/.style={font=\uifamily\fontsize{7.35}{8.3}\selectfont\bfseries,anchor=west,text=caseink},
  pathTerm/.style={font=\fontsize{7.55}{8.55}\selectfont,anchor=west,text=bodyink},
  pathQuiet/.style={font=\fontsize{6.6}{7.6}\selectfont,anchor=west,text=quietink},
  pathLink/.style={draw=black!48,line width=.55pt,-{Latex[length=1.25mm,width=.85mm]}},
  caseLink/.style={draw=ruledeep!90,line width=.9pt,rounded corners=.9mm,-{Latex[length=1.55mm,width=.95mm]}}
}
\tikzset{sceneTime/.style={pathTime,fill=black!2,draw=black!27,line width=.34pt,rounded corners=1.7pt,
    anchor=east,inner xsep=2.2pt,inner ysep=.65pt,outer sep=0pt,text height=4.8pt,text depth=1.25pt}}
\newcommand{\bigstep}[5]{%
  \node[rectangle,rounded corners=.95pt,fill=#4,text=white,minimum width=9pt,minimum height=9pt,inner sep=0pt,outer sep=0pt,font=\uifamily\fontsize{6.85}{7.2}\selectfont\bfseries] (#1dot) at (#2,6.36) {#3};%
  \node[pathStep] (#1text) at ({#2+.29},6.36) {#5};%
}
\newcommand{\annabubble}[5][.13]{%
  \begin{scope}[shift={(#2,0)}]
    \path[fill=white,draw=black!28,line width=.43pt,line join=round,rounded corners=2.6pt]
      (0,5.75)--(0,5.98)--(#3,5.98)--(#3,4.94)--(0,4.94)
      [sharp corners] --(0,5.25)--(-.205,5.40)--(0,5.49)--cycle;
    \node[uiQuote,anchor=west] at (.16,5.415) {#4};%
    \node[sceneTime] at ({#3-#1},5.98) {#5};%
  \end{scope}
}
\newcommand{\examplemark}[2]{\fill[black!76] (#1,#2) circle[radius=.055cm];}
\newcommand{\indexitem}[2]{%
  \draw[black!43,line width=.40pt,line cap=round] (13.695,#1)--(13.795,#1);%
  \node[pathTerm] at (13.94,#1) {#2};%
}
\newcommand{\exampleitem}[2]{%
  \examplemark{13.745}{#1}%
  \node[pathTerm] at (13.94,#1) {#2};%
}
\resizebox{\linewidth}{!}{%
\begin{tikzpicture}[x=1cm,y=1cm,every node/.style={inner sep=0pt,align=left}]
\path[use as bounding box] (0,-.62) rectangle (17.79,7.80);
\path[fill=white,draw=none,rounded corners=3pt] (.10,2.01) rectangle (8.59,7.65);
\begin{scope}
  \clip[rounded corners=3pt] (.10,2.01) rectangle (8.59,7.65);
  \fill[intentaccent!3] (.10,7.26) rectangle (8.59,7.65);
\end{scope}
\draw[intentaccent!57!black!48,line width=.46pt,rounded corners=3pt] (.10,2.01) rectangle (8.59,7.65);
\path[fill=white,draw=none,rounded corners=3pt] (8.79,2.01) rectangle (13.15,7.65);
\begin{scope}
  \clip[rounded corners=3pt] (8.79,2.01) rectangle (13.15,7.65);
  \fill[useaccent!3] (8.79,7.26) rectangle (13.15,7.65);
\end{scope}
\draw[useaccent!57!black!48,line width=.46pt,rounded corners=3pt] (8.79,2.01) rectangle (13.15,7.65);
\node[phaseTitle,text=ruledeep] at (.34,7.42) {Representation continuity};
\node[phaseTitle,text=resultdeep] at (9.02,7.42) {Representation in use};

\path[fill=portraitAccent!6,draw=portraitAccent!40,line width=.36pt] (.58,6.94) circle (.24);
\begin{scope}\clip (.58,6.94) circle (.235);\begin{scope}[shift={(.58,6.90)},scale=.42]\caseperson[0]{0}\end{scope}\end{scope}
\node[pathUItitle] at (.90,7.08) {Anna \textmd{/ Project coordinator}};
\node[pathUI,text=quietink] at (.90,6.79) {Making room for writing between meetings.};
\node[pathQuiet] at (9.03,6.94) {Which Monday time fits the revised rule?};

\path[fill=black!6,draw=none] (4.14,2.60) rectangle (4.38,5.83);
\draw[black!66,line width=.84pt,dash pattern=on 3.6pt off 2.2pt] (4.26,5.83)--(4.26,3.63);
\draw[black!66,line width=.84pt,dash pattern=on 3.6pt off 2.2pt] (4.26,3.34)--(4.26,2.60);
\draw[black!64,line width=.67pt] (4.05,5.83)--(4.47,5.83) (4.14,2.60)--(4.38,2.60);
\node[boundaryLabel] at (4.26,6.20) {Task\\boundary};
\bigstep{agree}{.53}{1}{ruledeep}{Agree on a rule}
\bigstep{revise}{5.13}{2}{ruledeep}{Revise and confirm}
\bigstep{apply}{9.18}{3}{resultdeep}{Apply the rule}
\begin{scope}[shift={(.68,5.455)},scale=.60]\caseperson{0}\end{scope}
\annabubble[.49]{1.22}{2.85}{``I write best in the\\morning. Calls are\\easier later.''}{Today}
\begin{scope}[shift={(4.98,5.455)},scale=.60]\caseperson{1}\end{scope}
\annabubble{5.54}{2.95}{``Mornings still feel\\fragmented. I need more\\room to write.''}{Next week}
\casecard{8.92}{4.94}{12.92}{5.98}
\pic[draw=quietink,line width=.55pt,scale=.51] at (9.17,5.68) {meetingCalendar};
\node[uiQuote,anchor=west] at (9.42,5.68) {Monday request};
\node[uiQuote,anchor=west] at (9.10,5.40) {A teammate proposes};
\node[uiQuote,anchor=west] at (9.10,5.12) {10:30 or 14:00};
\node[sceneTime] at (12.79,5.98) {Later};
\draw[pathLink] (2.19,4.92)--(2.19,4.775);
\draw[pathLink] (6.54,4.92)--(6.54,4.775);
\node[pathUI,anchor=center] at (2.19,4.65) {Agreed with AI};
\node[pathUItitle,anchor=center] at (2.19,4.36) {Protect morning writing};
\node[pathUI,anchor=center] at (6.54,4.65) {AI suggests};
\node[pathUItitle,anchor=center] at (6.54,4.36) {A longer writing block?};
\draw[pathLink] (10.92,4.94)--(10.92,4.29);
\node[pathQuiet,anchor=center,fill=white,inner xsep=1.6pt,inner ysep=.5pt] at (10.92,4.615) {Rule enforcement};
\draw[pathLink] (2.19,4.185)--(2.19,4.06);
\draw[pathLink] (6.54,4.185)--(6.54,4.06);

\path[fill=white,draw=ruledeep!48,line width=.5pt,rounded corners=1.5pt] (.32,2.84) rectangle (4.07,4.05);
\path[fill=intentaccent!8,rounded corners=1.2pt] (.34,3.70) rectangle (4.05,4.03);
\node[pathUItitle,text=ruledeep] at (.48,3.866) {Meeting rule \#17};
\node[pathUI] at (.48,3.49) {Earliest};\node[pathUItitle,anchor=east] at (3.90,3.49) {10:00};
\node[pathUI] at (.48,3.18) {Preference};\node[pathUI,anchor=east] at (3.90,3.18) {afternoons};
\node[pathUI,text=quietink] at (.48,2.99) {\ldots};
\path[fill=white,draw=ruledeep!48,line width=.5pt,rounded corners=1.5pt] (4.59,3.16) rectangle (8.49,4.05);
\path[fill=intentaccent!8,rounded corners=1.2pt] (4.61,3.70) rectangle (8.47,4.03);
\node[pathUItitle,text=ruledeep] at (4.75,3.866) {Rule \#17 \textmd{/ proposed}};
\node[pathQuiet,anchor=east] at (8.32,3.28) {the rule returns};
\node[pathUI] at (4.75,3.49) {Earliest};\node[pathUItitle,anchor=east] at (8.32,3.49) {11:00};
\node[pathUI,text=quietink] at (4.75,3.28) {\ldots};
\draw[caseLink] (4.07,3.49) -- (4.58,3.49);
\draw[pathLink] (6.54,3.16)--(6.54,3.04);
\path[fill=ruledeep,rounded corners=1.7pt] (5.41,2.645) rectangle (7.67,3.045);
\node[pathUItitle,anchor=center,text=white] at (6.54,2.845) {Anna accepts};
\path[fill=white,draw=resultdeep!51,line width=.55pt,rounded corners=1.5pt] (8.92,3.12) rectangle (12.92,4.28);
\path[fill=useaccent!8,rounded corners=1.2pt] (8.94,3.90) rectangle (12.90,4.26);
\node[pathUItitle,text=resultdeep] at (9.09,4.08) {System checks times};
\node[pathUI] at (9.09,3.70) {Rule \#17: weekdays};
\node[pathUI] at (9.09,3.41) {Earliest = 11:00};

\draw[caseLink,draw=resultdeep] (7.67,2.845) -- (8.69,2.845) -- (8.69,3.70) -- (8.91,3.70);
\draw[pathLink] (10.92,3.12)--(10.92,2.975);
\path[fill=white,draw=black!28,line width=.4pt,rounded corners=1.5pt] (8.92,2.115) rectangle (12.92,2.97);
\draw[black!17,line width=.35pt] (9.06,2.54)--(12.78,2.54);
\draw[resultdeep,line width=.84pt,line cap=round] (9.10,2.69)--(9.23,2.82) (9.10,2.82)--(9.23,2.69);
\node[pathUItitle] at (9.41,2.755) {10:30};\node[pathUI,anchor=east,text=resultdeep] at (12.73,2.755) {now blocked};
\draw[black!68,line width=.81pt,line cap=round] (9.095,2.345)--(9.14,2.29)--(9.255,2.41);
\node[pathUItitle] at (9.41,2.34) {14:00};\node[pathUI,anchor=east] at (12.73,2.34) {still allowed};
\systemrail{intentaccent!55!gray}{.32}{2.12}{8.49}{2.52}
\node[pathUI] at (.51,2.32) {System maintains the rule};
\uibutton{5.20}{2.16}{6.45}{2.48}\node[pathUI,anchor=center] at (5.825,2.32) {Edit rule};
\uibutton{6.63}{2.16}{8.30}{2.48}\node[pathUI,anchor=center] at (7.465,2.32) {Stop reuse};
\draw[black!37,line width=.4pt]
  (13.18,7.35) -- (13.37,7.35) -- (13.37,2.17) -- (13.18,2.17);
\node[rotate=90,font=\fontsize{7.1}{8.2}\selectfont\itshape,text=black!83,fill=white,inner xsep=3pt,inner ysep=.5pt] at (13.37,4.76) {How is the rule represented and used?};

\draw[black!35,line width=.38pt]
  (.36,2.01) -- (.36,1.79) -- (12.87,1.79) -- (12.87,2.01);
\node[font=\fontsize{7.1}{8.2}\selectfont\itshape,text=black!83,fill=white,inner xsep=4pt,inner ysep=0pt] at (6.615,1.79) {Does the same rule still guide later work?};
\begin{scope}[yshift=-.67cm]
\path[draw=black!23,fill=white,line width=.46pt,rounded corners=.5pt]
  (.10,.35) rectangle (13.15,2.22);
\node[panelGroup,text=black,anchor=west] at (.42,1.985) {Lifecycle reach};
\node[panelAside,text=black!76,anchor=east] at (12.86,1.985) {Highest supported reach per corpus record ($N=241$)};
\draw[black!20,line width=.35pt] (.40,1.745) -- (12.85,1.745);
\begin{scope}[yshift=.22cm]
\foreach \x in {3.3625,6.625,9.8875}{
  \draw[black!18,line width=.35pt] (\x,.43) -- (\x,1.18);
}
\foreach \x/\level in {.32/L0,3.5825/L1,6.845/L2,10.1075/L3}{
  \path[draw=black!29,fill=black!3,line width=.35pt,rounded corners=1pt]
    (\x,.915) rectangle ({\x+.36},1.205);
  \node[panelAside,text=black] at ({\x+.18},1.06) {\level};
}
\tikzset{reachName/.style={font=\fontsize{7.45}{8.4}\selectfont,text=black,anchor=base west},
         reachCount/.style={font=\fontsize{7.1}{8.1}\selectfont\mdseries,text=black,anchor=base west}}
\node[reachName] (reachZero) at (.79,.97) {Signal};
\node[reachCount] at ([xshift=2.4pt]reachZero.base east) {(16)};
\node[reachName] (reachOne) at (4.0525,.97) {Scaffold};
\node[reachCount] at ([xshift=2.4pt]reachOne.base east) {(82)};
\node[reachName] (reachTwo) at (7.315,.97) {Session};
\node[reachCount] at ([xshift=2.4pt]reachTwo.base east) {(129)};
\examplemark{10.675}{1.057}
\node[reachName,text=ruledeep] (reachThree) at (10.84,.97) {\textbf{Substrate}};
\node[reachCount] at ([xshift=2.4pt]reachThree.base east) {(14)};
\begin{scope}[shift={(1.73,.65)},scale=.60]
  \path[draw=lifeaccent,fill=white,line width=.60pt,rounded corners=1.5pt]
    (-.56,-.25) rectangle (.56,.30);
  \path[draw=lifeaccent,fill=white,line width=.60pt]
    (-.35,-.25) -- (-.43,-.40) -- (-.08,-.25);
  \draw[white,line width=1pt] (-.36,-.25) -- (-.07,-.25);
  \draw[black!60,line width=.65pt,line cap=round] (-.38,.12) -- (.33,.12);
  \draw[black!60,line width=.65pt,line cap=round] (-.38,-.045) -- (.16,-.045);
\end{scope}
\begin{scope}[shift={(4.80,.64)},scale=.58]\reachstateglyph\end{scope}
\draw[black!48,line width=.55pt,dash pattern=on 1.4pt off 1.4pt] (5.095,.64) -- (5.42,.64);
\node[panelTitle,text=black] at (5.62,.64) {?};
\begin{scope}[shift={(8.33,.64)},scale=.47]
  \draw[intentaccent,line width=.7pt,-{Latex[length=1.1mm,width=.75mm]}]
    (-.53,.38) .. controls (-1.34,.51) and (-1.19,-.50) .. (-.39,-.50)
    .. controls (.61,-.52) and (.86,.33) .. (.28,.40);
  \begin{scope}[shift={(-.37,-.06)}]\reachstateglyph\end{scope}
  \begin{scope}[shift={(.03,-.08)}]\reachpencilglyph\end{scope}
\end{scope}
\draw[black!53,line width=.5pt,dash pattern=on 1.8pt off 1.6pt] (11.02,.41) -- (11.02,.87);
\begin{scope}[shift={(10.55,.65)},scale=.50]\reachstateglyph\end{scope}
\begin{scope}[shift={(11.52,.65)},scale=.50]\reachstateglyph\end{scope}
\draw[intentaccent,line width=.7pt,-{Latex[length=.85mm,width=.6mm]}]
  (10.77,.65) -- (11.30,.65);
\begin{scope}[shift={(11.70,.71)},scale=.42]\reachpencilglyph\end{scope}
\draw[useaccent,line width=.7pt,-{Latex[length=.85mm,width=.6mm]}] (11.80,.65) -- (12.15,.65);
\path[draw=useaccent!75,fill=white,line width=.5pt,rounded corners=.5pt]
  (12.15,.51) rectangle (12.49,.79);
\draw[useaccent,line width=.75pt,line cap=round,line join=round]
  (12.21,.65) -- (12.285,.59) -- (12.43,.72);
\end{scope}

\end{scope}

\path[draw=black!25,line width=.45pt,rounded corners=1pt,fill=black!1] (13.63,-.32) rectangle (17.69,7.65);
\begin{scope}[xshift=.22cm]
\tikzset{sidebarSection/.style={pathGroup,font=\fontsize{8.05}{9.05}\selectfont\bfseries,text=black}}
\node[sidebarSection] at (13.86,7.25) {Intent representations};
\draw[black!20,line width=.35pt] (13.64,7.01)--(17.28,7.01);

\begin{scope}[xshift=.25cm]
\pic[draw=roleaccent!78!black,line width=.68pt,scale=.68] at (13.745,6.78) {roleicon};
\node[pathGroup,text=black] at (13.94,6.78) {Semantic role};
\indexitem{6.37}{Goal}\indexitem{6.05}{Request}\exampleitem{5.73}{Preference}
\exampleitem{5.41}{Constraint}\indexitem{5.09}{Plan}\indexitem{4.77}{Interpretive support}\indexitem{4.45}{Reusable specification}

\pic[draw=formaccent!78!black,line width=.68pt,scale=.68] at (13.745,3.99) {formicon};
\node[pathGroup,text=black] at (13.94,3.99) {Structural form};
\exampleitem{3.58}{Named attributes}\indexitem{3.26}{Item set}\indexitem{2.94}{Ordered sequence}
\indexitem{2.62}{Nested structure}\indexitem{2.30}{Typed relations}\indexitem{1.98}{Spatial arrangement}
\end{scope}

\draw[black!24,line width=.4pt] (13.64,1.59)--(17.28,1.59);
\pic[draw=capaccent!78!black,line width=.68pt,scale=.68] at (13.665,1.21) {capicon};
\node[sidebarSection] at (13.86,1.21) {System capabilities};
\begin{scope}[xshift=.25cm]
\exampleitem{.80}{Rule enforcement}\indexitem{.48}{Procedure execution}\indexitem{.16}{Memory operations}
\end{scope}
\end{scope}

\node[pathQuiet,anchor=east] (sharedExampleKey) at (17.69,-.62) {Shown in this example};
\coordinate (sharedNoteLeft) at (.10,0);
\node[anchor=base west,font=\fontsize{6.85}{8.1}\selectfont,text=black] at (sharedNoteLeft |- sharedExampleKey.base)
  {\textbf{Example:} The same rule returns next week. Anna approves an edit, and the scheduler checks times against the revised rule.};
\begin{scope}[shift={([xshift=-4.1pt]sharedExampleKey.west)}]
  \examplemark{0}{0}%
\end{scope}
\end{tikzpicture}%
}%
\endgroup%

\caption{\textbf{Following intent across a task boundary.}
In this constructed example, Anna's concern about fragmented mornings prompts
a proposed revision to rule \#17, accepted before later use. Only part of the
rule is shown. The surrounding panels summarize representation profiles, system
support, and cumulative lifecycle reaches, not required stages.}
\Description{An abbreviated, constructed scheduling conversation follows rule 17.
Anna says she writes best in the morning and finds calls easier later. An AI
and Anna agree to protect morning writing. A partial view of the agreed rule
shows earliest time 10:00 and an afternoon preference, with an ellipsis for
other terms. The same rule returns the next week. Anna says mornings still
feel fragmented and she needs more room to write, without specifying a field
or time to change. The AI suggests a longer writing block as a question.
A proposed view of rule 17 shows earliest time 11:00 and an ellipsis for
unchanged terms, including the weekday scope and afternoon preference.
Anna accepts before the revision reaches the later checking operation.
A Monday request offers 10:30 or 14:00. The system checks the accepted rule,
blocks 10:30, and permits 14:00. Interpretation is provisional until agreement;
the partial views and abbreviated dialogue do not specify all intent content
or every conversational step. The rule is the continuing representation, the
time check is the operation, and the permitted times are its affected result.
Edit rule and Stop reuse remain available. Four cumulative evidence reaches, not required
chronological stages, are shown below the case: Signal 16, Scaffold 82,
Session 129, and Substrate 14, totaling 241 records at their highest established
reach. The levels L0 through L3 and their icons remain visible; plain parenthesized numbers give corpus counts. Only the name Substrate is highlighted. One right-aligned legend below both panels reads ``Shown in this example'' for the filled dot marking Substrate and the illustrated vocabulary entries. A note outside the frames, on the same line as the legend, explains why this constructed example illustrates Substrate: the same rule returns the next week, Anna approves an edit, and the scheduler uses the revised rule to check meeting times. The right panel groups seven semantic roles and six structural forms under Intent representations. A separate heading, System capabilities, lists rule enforcement, procedure execution, and memory operations. Two labeled frames separate representation continuity from representation in use. Numbered action headings guide the story: agree on a rule, revise and confirm it, then apply it. A labeled vertical dashed band separates today from the return the next week. All taxonomy entries have the same type and alignment. A filled dot before Preference, Constraint, Named attributes, and Rule enforcement identifies what the example illustrates; the other terms begin with a short dash. Continuity and lifecycle share sky-blue accents; the later-use
path is plum. A thin gray side guide relates the worked use case to the
analytical panel, matching the lower guide to lifecycle reach. These guides
indicate analytical correspondences, not system actions. The lower guide asks whether the same rule still guides later work. The right-hand guide asks how the rule is represented and used.
Interface cards use sans-serif text, while analytical panels
use serif text.}
\label{fig:analysis-framework}
\end{teaserfigure}
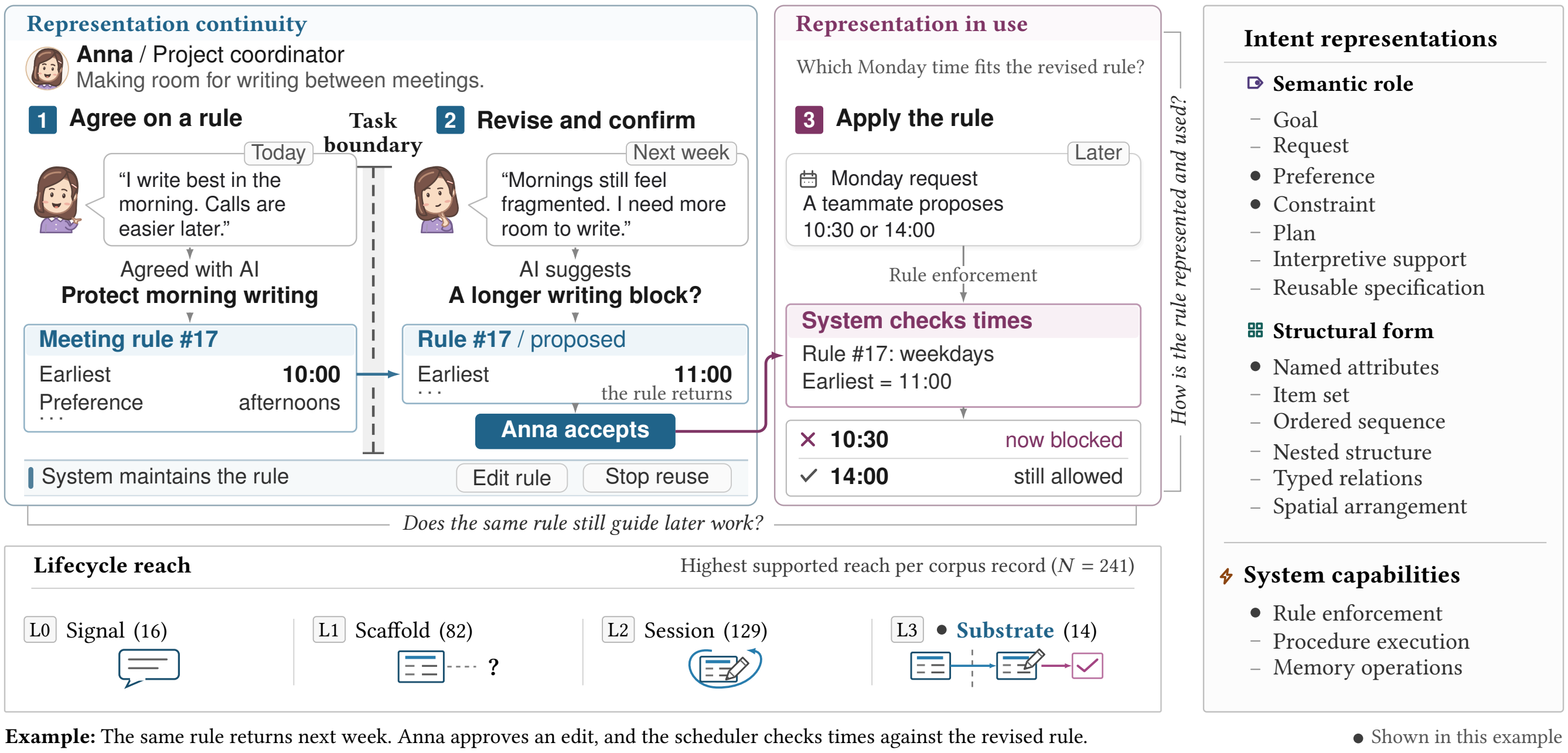
\maketitle

\section{Introduction}

A writer revising a draft with AI might ask for a shorter paragraph or a more formal tone throughout the document. When the writer returns to the draft, the tone preference may still apply even though the request to shorten that paragraph has served its purpose. Saving the draft does not tell us whether the tool retained either instruction or whether the writer can revise it before the tool uses it again.

Interfaces differ in how they handle an instruction after its first use. In a conventional prompt interface, an instruction enters the next generation request without becoming a separately addressable object. \sys{ConstitutionMaker} turns praise, critique, or rewrites into principles that users can inspect and edit during chatbot authoring; their return in later work is not reported~\cite{ref_62}. \sys{AutoSkill} maintains recurring requirements and procedures in \texttt{SKILL.md} artifacts that people can inspect, revise, and retrieve for later requests~\cite{yang2026autoskill}. These paths differ in what remains available and what people can do with it. Comparing them requires following the intent that shaped the work, which may have a different lifetime from the saved output or transcript.

\begin{figure*}[t]
\centering
\includegraphics[width=0.96\textwidth]{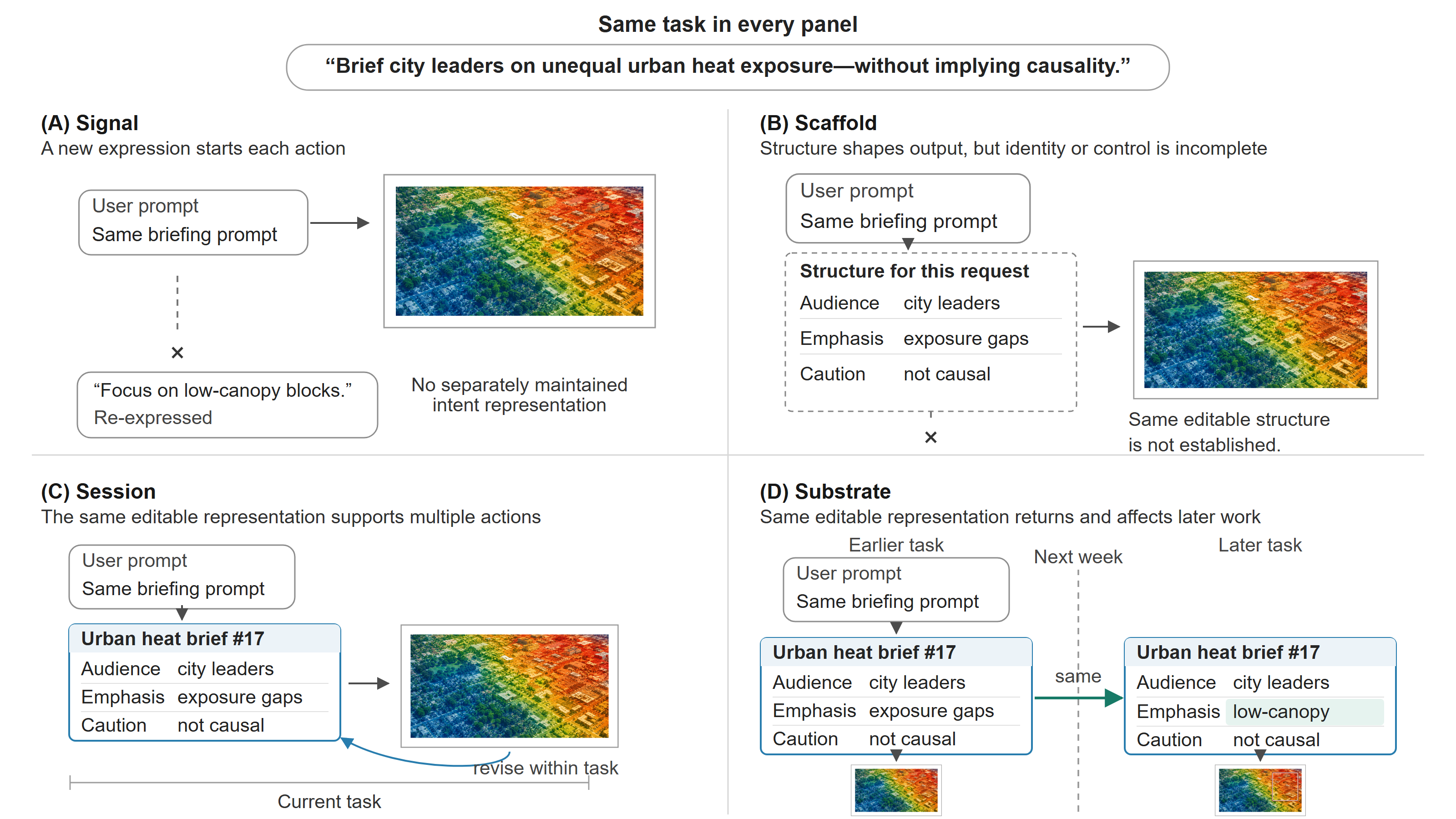}
\caption{The panels illustrate four lifecycle reaches of expressed intent using the same urban-heat briefing prompt. Signal captures a fresh expression without a maintained intent representation. Scaffold adds structure with incomplete evidence for a continuing intent work product. The illustrated Session example keeps an intent work product available for reasoning and revision across actions within one task. Substrate brings that representation into later work, where it remains changeable and affects a subsequent artifact. We report the highest documented reach for each record.}
\Description{A four-panel comparison begins each lifecycle reach with the same user prompt for an urban-heat briefing. Signal shows separate prompts producing an artifact without a maintained intent representation. Scaffold routes the prompt into system-generated structure for one request without established survival or direct user editing. Session routes the prompt into one editable brief that supports revisions within the current task. Substrate shows the prompt producing a named brief that returns the next week, is revised, and changes a later slide.}
\label{fig:grounded-lifecycle-reaches}
\end{figure*}

To compare these designs, we distinguish what a person wants from how the system represents it. We use \textbf{intent} to mean an orientation or commitment that directs an artifact, an action, or later system behavior. An \textbf{intent representation} is a system-identifiable encoding of that orientation or commitment. Its content may include an interpretation, rationale, or unresolved question when that material helps explain or enact the commitment. Stored facts do not become intent simply because a system retains them. A person may state intent, AI may propose it, or a system may infer it and seek confirmation.

We then trace the \textbf{intent lifecycle} of that same representation: whether it remains available over time, can be changed by the user, and affects subsequent work. Following it distinguishes a request that must be expressed anew from a commitment available for revision and reuse.

Knowing that a representation persists does not tell us what it expresses or what the system can do with it. A goal may remain a sentence, become a named field, or sit at the root of a hierarchy. A list can display suggestions or provide steps that the system executes. Its meaning and organization describe the representation; execution requires a mechanism implemented through it. Comparing intent across systems therefore requires distinguishing the represented content from what the system does with it.

Existing work explains how people formulate prompts, manipulate reified tools, and construct instructions through interaction~\cite{gao2024chi,riche2025instruments,shen2026iai,kim2026intentflow}. Our comparison follows an identified representation into subsequent work, asking whether its described structure, implemented capabilities, and reported continuity concern the same object. An editable preference and a memory mechanism can coexist without establishing that the preference a person changes is the unit used later.

We address these questions through two analyses of one iteratively assembled corpus of 241 academic system and interaction-probe records. Seven dimensions characterize intent lifecycles; four cumulative reaches summarize documented continuation: Signal, Scaffold, Session, and Substrate. The second analysis describes the meaning and organization of intent representations, and the operations that systems implement through them. It distinguishes semantic roles, structural forms, and operational capabilities.

The lifecycle analysis identifies a \textbf{task-boundary bottleneck in documented continuation}. Support for an intent work product across actions within a task is more widely documented than the same representation's return, continued user control, and effect on later work. This finding concerns evidence for the complete continuation path, not the general capacity of systems to retain information.

The representation analysis addresses a complementary question about what intent representations express and what systems implement through them. Detailed graphs and spatial structures may remain task-bound, while compact natural-language preferences return. Such contrasts require examining a representation's content and supported operations separately from its lifecycle reach.

The six explanatory cases connect the analyses by asking whether the intent representation that users can inspect or revise is also the one that affects later system behavior. For an editable plan, this means identifying which version the system uses when work resumes and how a person's revision affects later steps. Three cases follow continuing plans, preferences, or policies into later operations; three comparison cases show which parts of similar continuation paths remain unestablished. When a handoff creates a new object, we trace how it was derived rather than treating it as the same representation.

We contribute:

\begin{enumerate}
\item \textbf{A lifecycle analysis of intent after expression} that characterizes seven dimensions and four cumulative evidence reaches. It distinguishes retention, user maintenance, and later effect, and identifies a narrowing in documented cross-task continuation.
\item \textbf{A compositional vocabulary for intent representations and system support} that separates semantic roles and structural forms from implemented capabilities. It supports comparison of what people can address and what systems do through it, without inferring functionality or continuity from representational richness.
\item \textbf{A case-based synthesis of lifecycle and representation} that examines who can revise the representation guiding later work and what authorizes its use. Three paired comparisons inform design choices and research questions about when systems should reuse earlier intent and how users can intervene.
\end{enumerate}

\section{Related Work}

\subsection{Expressing and Interacting with Intent}

Recent frameworks provide a vocabulary for describing interaction with generative AI. Surveys organize systems by purpose, feedback, control, engagement, domain, and evaluation~\cite{shi2023hci}. Gao et al. distinguish workflow phases and interaction modes~\cite{gao2024chi}; Tsiakas and Murray-Rust examine primitives and message-exchange patterns~\cite{tsiakas2024primitives}; and Shen et al. trace how people, interfaces, prompts, artifacts, and models participate in constructing instructions~\cite{shen2026iai}. Their primary units are the episodes, phases, entities, and exchanges through which people and AI act on one another.

Co-creative frameworks shift attention from interaction episodes to relations around a shared product. They examine turn-taking and contribution~\cite{rezwana2023cofi}, negotiated control~\cite{moruzzi2024usercentered}, nonlinear creative work~\cite{zhou2024nonlinear}, communication beyond artifacts~\cite{rezwana2025faico}, and hybrid creative configurations~\cite{davis2025ccdf}. Design principles similarly foreground co-creation, variability, mental models, and appropriate reliance~\cite{weisz2024principles}. These accounts extend the comparison from individual exchanges to how people and AI organize collaborative activity.

Agency frameworks examine who can act and how control is distributed in a collaboration. Holter and El-Assady compare systems through agency, interaction, and adaptation~\cite{holter2024deconstructing}. Zhang et al. analyze agency patterns, the contexts in which they arise, and the controls through which they are enacted~\cite{zhang2025agency}; Holter et al. organize agency around its distribution, modeling, and attribution~\cite{holter2026agency}. Our lifecycle analysis asks a narrower temporal question: whether the same intent representation remains available, can still be changed by the user, and affects later work.

\subsection{Reifying and Structuring Intent}

The shift from an interaction episode to an operable intent representation draws on two longer traditions. Suchman treats plans not as programs that determine action but as resources that orient situated action~\cite{suchman1987plans}. Instrumental interaction argues that reifying a command into an inspectable object enables users to manipulate, reuse, and compose it~\cite{beaudouinlafon2000instrumental}. Recent interactive systems built around generative models make this argument concrete. Riche et al. reify prompted capabilities as reusable interface instruments and couple reification with reflection and grounding~\cite{riche2025instruments}. \sys{IntentFlow} externalizes changes in communicated intent, and \sys{IdeaBlocks} turns divergent graphic-design intents into blocks that can be expressed and reused~\cite{kim2026intentflow,choi2026ideablocks}. \sys{Semantic Commit} keeps natural-language directives as editable list items while inferred dependencies support conflict detection, impact analysis, and proposed revisions~\cite{vaithilingam2025semanticcommit}.

Related mechanisms have been explored in mixed-initiative design and visualization authoring, including user-correctable interpretations~\cite{gao2015datatone}, generation guided by editable constraints and content choices~\cite{kazi2017dreamsketch,cui2020texttoviz,wang2020datashot,wu2022multivision}, and structured representations connecting natural language to executable editing or dataflow operations~\cite{wang2023nlauthoring,yu2020flowsense}.

These systems make intent available as objects that people can operate on. A reusable block may preserve content without recording its revisions; a system may check dependencies between clauses even when users see only plain text. Our vocabulary distinguishes the content and organization of these objects from the mechanisms implemented through them. Lifecycle analysis follows what happens to the same object over time.

\subsection{Persistent State: Rationales, User Models, and Agent Memory}

Persistent intent also has precedents in earlier design traditions and adjacent research on user models and agent memory. Early design-rationale systems represented issues, alternatives, criteria, and arguments so that later participants could recover why a decision was made~\cite{conklin1988gibis,maclean1991qoc,lee1991drl}. This tradition demonstrates both the value of durable reasoning and the practical costs of producing it. Capture effort, notation overhead, workflow separation, granularity mismatch, and unevenly distributed benefits all limited adoption~\cite{lee1997design,buckinghamshum1994design,horner2006effective,grudin1994groupware,shipman1999formality}. AI-assisted extraction may lower authoring cost. People still need to judge whether an inferred rationale is faithful, usefully granular, and authorized to affect later action.

Adjacent research examines several other kinds of state. Some interfaces reify conversational material for later reuse~\cite{huang2023memory,yen2024memolet}. \sys{Gumbo}, an assistant built on a general user model (\sys{GUM}), maintains user-editable attributes for personalization~\cite{shaikh2025gum}. Agent-memory architectures maintain factual, experiential, or working state to improve an agent's future performance~\cite{liu2025agentmemory,packer2023memgpt,xu2025amem}. These systems illustrate the different objects and uses that persistence can involve. What survives may be a rationale, a selected conversational fragment, a model of the user, or state serving an agent. Its uses range from recall to influencing later behavior, and the user's ability to inspect and change it varies independently.

These traditions explain the value of reified commands, durable rationales, and retained state. Our contribution connects their descriptions to an object-centered account of later use. Calling a preference editable describes a control; calling a store persistent describes retention. Following the preference into the store's later operation lets us assess whether that control changes the state that actually influences behavior. The lifecycle analysis summarizes evidence for such paths across records. The representation vocabulary and case comparisons explain what participates in a path, how the system uses it, and where a change of identity or authority requires a separate account.

\section{Method}
\label{sec:method}

We compared 241 interactive AI systems and interaction probes to develop a framework for tracing intent from expression to later use. In this artifact review~\cite{stefanidi2023literature}, we used purposive sampling~\cite{suri2011purposeful,booth2016searching} to capture variation in how users express intent and how systems retain it.

We coded intent lifecycles from academic papers. Cross-task continuation required evidence that the same representation returned, that users could still change it, and that it affected later work. A plan that directs an agent's steps and a preference that shapes a page layout can both meet this test. We compared the content, structure, and use of intent representations, drawing on three pairs of cases to examine whether users could revise the representation that shaped later behavior.

\subsection{Corpus}
\label{subsec:corpus}

We included implemented designs in which a user's task or creative goal materially shaped AI generation or action, even for a single request. An \emph{interaction probe} is an artifact built to demonstrate or study an interaction pattern. We merged duplicate reports and counted distinct systems or probes in the same paper separately. Our initial 103 records drew in part on surveys by Hu et al.~\cite{hu2025dis} (189 papers on generative AI for art and creativity), Gao et al.~\cite{gao2024chi} (73 papers on human--large language model (LLM) interaction), and Shen et al.~\cite{shen2026iai} (66 systems across 12 interaction paradigms).

As in prior studies of creativity support tools~\cite{frich2019mapping} and co-creative systems~\cite{rezwana2023cofi}, we expanded the collection through targeted searches. Across three rounds, we searched the ACM Digital Library and arXiv, followed references, and checked system lists in related papers. Topics included intent, goals, constraints, planning, preferences, and design rationale. We found editable profiles and specifications, persistent rationale notes, and separately represented objectives~\cite{shaikh2025gum,vaithilingam2025semanticcommit,gmeiner2026pointaloud,lam2026jit}. In the third round, we also sought cases where persistence and user control diverged. For example, \sys{HIM-Agent} reuses inferred preferences across tasks~\cite{lyu2026personalalign}. Whether users can correct those preferences remains undocumented.

Of the 69 candidates from these searches, we screened out one paper published after July 31, 2026, and one benchmark study. Nine of the 67 papers assessed in full lacked a qualifying interactive system. The remaining 58 papers yielded 62 records. Fifty-six contributed one record each, one contributed two, and Riche et al.~\cite{riche2025instruments} contributed four, one per AI-Instruments probe.

We also screened papers from major HCI venues, including CHI, UIST, DIS, and IUI, through July 31, 2026. Of the 85 full texts assessed initially, ten lacked an implemented interactive system or a clear link between human intent and system behavior. The remaining 75 papers added 76 records because one paper described two distinct interaction probes. Both analyses used the same 241 records covered by lifecycle coding (Table~\ref{tab:evidence-layers}). The supplement lists these records and reports additional papers found eligible during follow-up screening.

\begin{table}[t]
\centering
\caption{Corpus snapshot and analytical coverage. Counts refer to system or probe records.}
\label{tab:evidence-layers}
\small
\begin{tabularx}{\columnwidth}{@{}>{\raggedright\arraybackslash}p{.30\columnwidth}>{\raggedright\arraybackslash}X@{}}
\toprule
Layer & Records and analytical use \\
\midrule
Reported snapshot & 241 unique academic system or interaction-probe records \\
Lifecycle analysis & $N=241$; seven dimensions, cumulative reaches, and cross-dimensional associations \\
Representation analysis & Vocabulary for representations and system support; category definitions, diagnostic boundaries, corpus anchors, and explanatory cases \\
\bottomrule
\end{tabularx}
\end{table}

\subsection{Two Analyses}
\label{subsec:analyses}

\textbf{Analysis 1: Intent lifecycle.} Starting from survey-derived seed papers, two authors jointly compared how systems captured, structured, maintained, changed, and traced intent, and how it related to an artifact. This comparison produced the seven dimensions in Table~\ref{tab:lifecycle-dimensions}. Each dimension asks a separate question. For example, a representation can remain editable even when its revision history is unavailable, and an artifact-coupled representation can have either a short or a long lifetime.

\begin{table*}[t]
\centering
\caption{The seven lifecycle dimensions, coded for all 241 academic records.}
\label{tab:lifecycle-dimensions}
\small
\begin{tabularx}{\textwidth}{@{}>{\raggedright\arraybackslash}p{.18\textwidth}>{\raggedright\arraybackslash}p{.46\textwidth}>{\raggedright\arraybackslash}X@{}}
\toprule
Dimension & Coding question & Recorded values \\
\midrule
Capture & How does intent enter the system? & natural language, interaction, direct edit, structured selection, or mixed \\
Structuring & Is intent differentiated into addressable parts, controls, or relations? & none, implicit, or explicit \\
Persistence & How long does the same identified intent representation remain available? & none, within task, or across tasks \\
Accumulation & Do later interactions append to, revise, or merge the maintained intent? & none, weak, within task, or across tasks \\
Transformability & Can the user operate on intent apart from triggering another generation? & none, partial, or full \\
Traceability & Does the system retain or expose where intent came from and how it changed? & none, implicit, or explicit \\
Intent--artifact relation & What happens to intent in relation to the artifact it helps produce? & consumed, coupled, or decoupled \\
\bottomrule
\end{tabularx}
\end{table*}

We count intent as structured when a paper describes a system representing parts of what the user wants separately. For example, a briefing request can be represented by an \textit{Audience} field (city leaders) and a \textit{Caution} field (avoid causal claims). The system can refer to either requirement individually. Requirements expressed through dedicated controls, or relations between steps in a plan, can also provide structure. Whether users can edit the representation or use it again is assessed separately.

Four cumulative reaches group records by the conditions their publications establish. \textit{Signal} records capture intent without establishing qualifying structure. \textit{Scaffold} records establish structure but not a continuing intent work product that meets all across-action conditions. \textit{Session} records establish such a work product: an identifiable representation that survives across actions, remains directly inspectable or revisable, and supports the user's reasoning about the task. \textit{Substrate} records additionally show the same representation returning in later work, remaining changeable by the user, and affecting later behavior. Each reach requires support for all preceding conditions.

The Scaffold--Session boundary concerns what the representation is used for, not editability alone. Editable templates and parameter panels can remain scaffolds for producing an output. Session requires an intent work product that users revisit to understand or reason about the task, compare intended alternatives, or make decisions. This can occur within the same AI-assisted workflow. Transformability records which operations are available. It does not tell us whether users rely on the representation to make such decisions.

User maintenance required a documented way to revise the same retained representation or withdraw it from later use. Direct manipulation and feedback incorporated into that representation could both qualify. Initial approval alone, edits confined to a current output, and saving a separately maintained copy were insufficient.

For this assignment, a \emph{task boundary} is a documented resumption after the current activity ends: reopening a project after a work break, a later page load or browser session, or a later scheduled work period. Users can resume the same project with the same goal. These examples differ in how much time passes between episodes and how much the context changes. Work can also pass from one tool or institution to another within a single episode. If this handoff creates a new representation, we treat it as a translation of the original. We trace what carries over and whether the handoff changes who can revise the representation or authorize its use.

Of the seven lifecycle dimensions, three directly inform reach assignment: structuring, persistence, and transformability. Capture identifies how intent enters, accumulation and traceability describe its growth and history, and the intent--artifact relation distinguishes consumed, coupled, or separately available intent. The cumulative rule combines the role of intent as a work product with continuity and user control; neither editability nor retention alone determines reach. A higher reach does not imply a better design. The other dimensions distinguish records with the same reach.

\textbf{Analysis 2: Intent representations and system support.} During comparative reading, two authors identified distinctions that lifecycle reach did not capture. Joint discussion separated the semantic roles and structural forms of identified intent representations from operational capabilities supported by the surrounding system. Role and form describe represented content and organization; a capability claim requires documented behavior through that representation. Neither a category name nor the model's general ability establishes this support. We refined the vocabulary by returning to concrete systems and testing what distinguished each category from a plausible look-alike. All categories retain the intent boundary defined in the Introduction; handoffs that create a new representation are analyzed separately as translations.

\subsection{Analysis Procedure}
\label{subsec:coding}

\textbf{Eligibility and representation identity.} Eligibility requires an implemented interactive system in which human task or creation intent affects interaction, or a mechanism maintaining such intent with an observable interaction consequence. Within each record, we inventory candidate encodings for lifecycle assessment. Source artifacts, generated outputs, workflow traces, and internal state qualify only when they themselves represent an orientation or commitment. We distinguish representations when the system distinguishes their identities or lifetimes; one object can combine several semantic roles. Corpus eligibility is therefore broader than the presence of a separately identifiable intent representation. Lifecycle assessment covers every eligible record; the vocabulary describes qualifying representations and mechanisms implemented through them.

Identity concerns whether later use draws on the same retained object, even if its content has changed. A named entry, an editable file, or a continuing object within a project can identify the unit being followed; an explicit identifier is useful but not required. Revision means editing that object's content. For example, changing a saved meeting preference from favoring mornings to avoiding them reverses the preference but preserves the entry's identity. If the system inserts that preference into a later prompt, it still draws on the saved entry. If a user copies the same wording into a new entry and maintains it separately, we follow the two entries as distinct representations. Neither keeping the same entry nor preserving its wording tells us whether earlier approval still applies in the new context.

\textbf{Lifecycle coding and adjudication.} After jointly developing the dimensions and testing their boundaries on a calibration set, two authors independently coded an initial set of 103 records (42.7\% of the corpus) for the seven lifecycle dimensions and highest supported reach. The second author subsequently reviewed the coding for the additional 138 records. Coding disagreements were resolved through discussion of the relevant full-text evidence. Survival, user change, and later effect must concern the same candidate; evidence from different objects cannot be combined. We treat a condition as established only when the publication provides sufficiently clear evidence for it. Each record receives the highest reach supported by any one candidate under Signal $\prec$ Scaffold $\prec$ Session $\prec$ Substrate. Reported lifecycle distributions and cross-dimensional analyses use the resulting consensus labels.

\textbf{Vocabulary development.} Comparative reading and joint discussion focused on cases that shared a reach and differed in meaning, organization, or system support. We retained categories that captured a recurring distinction, could be stated as a diagnostic question, and separated a corpus example from a common non-example. One coder subsequently indexed the corpus to broaden the search for examples and counterexamples. This indexing supports evidence retrieval, not estimates of category prevalence or associations. Table~\ref{tab:representation-taxonomies} presents the resulting categories and diagnostic criteria.

\textbf{Coverage and coding agreement.} The lifecycle counts summarize the 241 records in our corpus. Following review and discussion, we assessed agreement on the 103 initially independently coded records using exact agreement and Cohen's $\kappa$. Agreement for the highest supported lifecycle reach was $80.6\%$ ($\kappa=.71$). Across the seven dimensions, agreement was $98.1\%$ for capture ($\kappa=.93$), $85.4\%$ for structuring ($\kappa=.67$), $83.5\%$ for persistence ($\kappa=.63$), $91.3\%$ for accumulation ($\kappa=.83$), $72.8\%$ for transformability ($\kappa=.60$), $96.1\%$ for traceability ($\kappa=.32$), and $97.1\%$ for intent--artifact relation ($\kappa=.94$). Overall exact agreement across reach and the seven dimensions was $88.1\%$. Indexing with the representation and capability categories was not independently double-coded.

\section{The Lifecycle of Intent}\label{sec:findings}

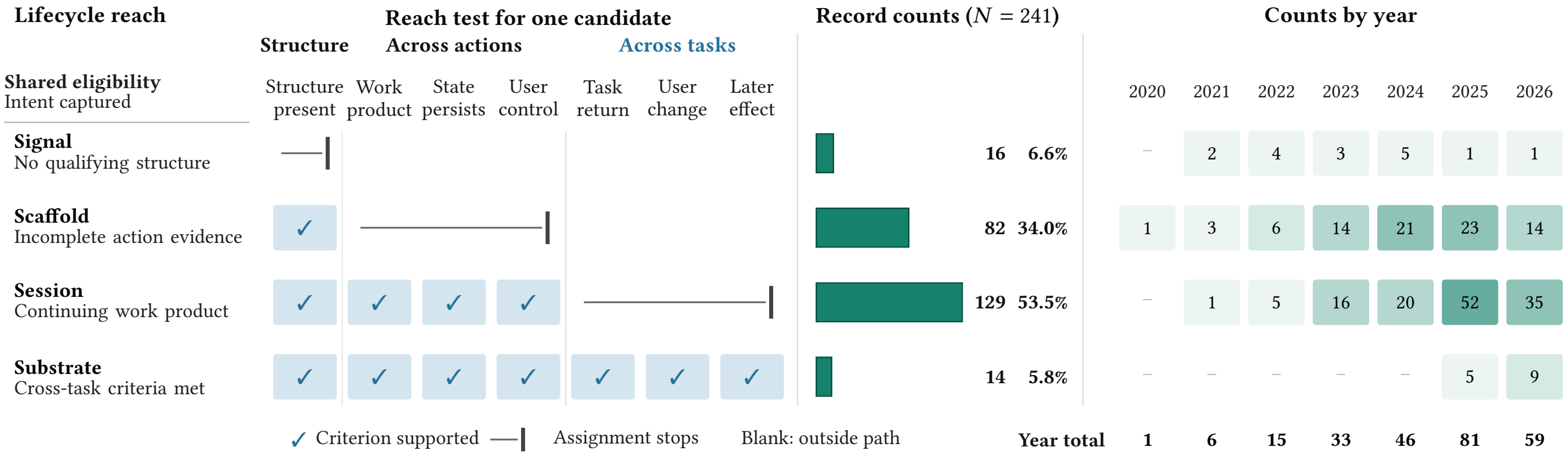
\begin{figure*}[t]
\centering
\begingroup%
\definecolor{intentaccent}{HTML}{287DAE}%
\definecolor{dataaccent}{HTML}{16836C}%
\colorlet{barcolor}{dataaccent}%
\colorlet{heatcolor}{dataaccent}%
\colorlet{crossheadcolor}{intentaccent!90!black}%
\colorlet{crossrulecolor}{intentaccent!65}%
\resizebox{\linewidth}{!}{%
\begin{tikzpicture}[
  font=\fontsize{6.3}{7.2}\selectfont,
  stage/.style={anchor=west, text width=2.90cm, align=left, xshift=-1.20cm, font=\fontsize{6.5}{7.4}\selectfont},
  bundlehead/.style={anchor=south, align=center, font=\fontsize{6.6}{7.4}\selectfont\bfseries, text=black!94},
  testhead/.style={anchor=north, align=center, font=\fontsize{6.3}{7.2}\selectfont, text=black!90, text width=.80cm, inner sep=0pt},
  met/.style={draw=none, fill=intentaccent!20, rounded corners=1pt, minimum height=.50cm, inner sep=0pt, font=\fontsize{6.5}{7.4}\selectfont\bfseries, text=intentaccent!90!black},
  stop/.style={draw=none, fill=none, rounded corners=1pt, minimum height=.50cm, inner sep=0pt},
  inactive/.style={draw=none, fill=none, rounded corners=1pt, minimum height=.50cm, inner sep=0pt},
  yearcell/.style={draw=none, rounded corners=1pt, minimum width=.62cm, minimum height=.50cm, inner sep=0pt, font=\fontsize{6.3}{7.2}\selectfont},
  heatlow/.style={fill=heatcolor!8},
  heatmidlow/.style={fill=heatcolor!18},
  heatmid/.style={fill=heatcolor!32},
  heathigh/.style={fill=heatcolor!48},
  heatmax/.style={fill=heatcolor!66},
  panelhead/.style={font=\fontsize{7.0}{7.9}\selectfont\bfseries, text=black!96},
  countlabel/.style={font=\fontsize{6.5}{7.4}\selectfont\bfseries, text=black!94, anchor=east, inner xsep=0pt}
]
\begin{scope}[xshift=1.20cm]
\node[panelhead, anchor=west, xshift=-1.20cm] at (.05,1.50) {Lifecycle reach};
\node[panelhead] at (4.62,1.50) {Reach test for one candidate};
\node[panelhead] at (9.12,1.50) {Record counts ($N=241$)};
\node[panelhead] at (13.56,1.50) {Counts by year};
  \node[anchor=north west, align=left, xshift=-1.20cm,
        inner sep=0pt,
        font=\fontsize{6.3}{7.2}\selectfont, text=black!88]
        at (.05,.88) {\textbf{Shared eligibility}\\[-1pt]Intent captured};
  \draw[black!28, line width=.45pt, xshift=-1.20cm]
        (.05,.34) -- (2.75,.34);

\node[bundlehead] at (2.16,1.00) {Structure};
\node[bundlehead] at (3.80,1.00) {Across actions};
\node[bundlehead, text=crossheadcolor] at (6.26,1.00) {Across tasks};
\node[testhead, text width=.86cm] at (2.16,.82) {Structure\\present};
\node[testhead] at (2.98,.82) {Work\\product};
\node[testhead] at (3.80,.82) {State\\persists};
\node[testhead] at (4.62,.82) {User\\control};
\node[testhead] at (5.44,.82) {Task\\return};
\node[testhead] at (6.26,.82) {User\\change};
\node[testhead] at (7.08,.82) {Later\\effect};

\draw[black!10, line width=.35pt] (2.57,.24) -- (2.57,-2.78);
\draw[black!12, line width=.4pt] (5.03,.24) -- (5.03,-2.78);
\draw[black!14, line width=.4pt] (7.58,1.32) -- (7.58,-2.78);
\draw[black!14, line width=.4pt] (10.72,1.32) -- (10.72,-2.78);

\node[stage] at (.05,0) {\textbf{Signal}\\[-1pt]{\color{black!88}\fontsize{6.3}{7.2}\selectfont No qualifying structure}};
\node[stop, minimum width=.70cm] at (2.16,0) {};
\draw[black!60, line width=.55pt] (1.90,0) -- (2.35,0);
\draw[black!74, line width=1.25pt] (2.41,-.18) -- (2.41,.18);
\node[inactive, minimum width=2.30cm] at (3.80,0) {};
\node[inactive, minimum width=2.30cm] at (6.26,0) {};
\fill[barcolor] (7.78,-.22) rectangle +(0.20,.44);
\draw[barcolor!60!black, line width=.40pt, line join=miter] ([xshift=.20pt,yshift=.20pt]7.78,-.22) rectangle ([xshift=-.20pt,yshift=-.20pt]7.98,.22);
\node[countlabel] at (9.88,0) {16};
\node[countlabel] at (10.56,0) {6.6\%};

\node[stage] at (.05,-.82) {\textbf{Scaffold}\\[-1pt]{\color{black!88}\fontsize{6.3}{7.2}\selectfont Incomplete action evidence}};
\node[met, minimum width=.70cm] at (2.16,-.82) {\ding{51}};
\node[stop, minimum width=2.30cm] at (3.80,-.82) {};
\draw[black!60, line width=.55pt] (2.77,-.82) -- (4.77,-.82);
\draw[black!74, line width=1.25pt] (4.83,-1.00) -- (4.83,-.64);
\node[inactive, minimum width=2.30cm] at (6.26,-.82) {};
\fill[barcolor] (7.78,-1.04) rectangle +(1.03,.44);
\draw[barcolor!60!black, line width=.40pt, line join=miter] ([xshift=.20pt,yshift=.20pt]7.78,-1.04) rectangle ([xshift=-.20pt,yshift=-.20pt]8.81,-.60);
\node[countlabel] at (9.88,-.82) {82};
\node[countlabel] at (10.56,-.82) {34.0\%};

\node[stage] at (.05,-1.64) {\textbf{Session}\\[-1pt]{\color{black!88}\fontsize{6.3}{7.2}\selectfont Continuing work product}};
\foreach \x in {2.16,2.98,3.80,4.62}
  \node[met, minimum width=.70cm] at (\x,-1.64) {\ding{51}};
\node[stop, minimum width=2.30cm] at (6.26,-1.64) {};
\draw[black!60, line width=.55pt] (5.23,-1.64) -- (7.23,-1.64);
\draw[black!74, line width=1.25pt] (7.29,-1.82) -- (7.29,-1.46);
\fill[barcolor] (7.78,-1.86) rectangle +(1.62,.44);
\draw[barcolor!60!black, line width=.40pt, line join=miter] ([xshift=.20pt,yshift=.20pt]7.78,-1.86) rectangle ([xshift=-.20pt,yshift=-.20pt]9.40,-1.42);
\node[countlabel] at (9.88,-1.64) {129};
\node[countlabel] at (10.56,-1.64) {53.5\%};

\node[stage] at (.05,-2.46) {\textbf{Substrate}\\[-1pt]{\color{black!88}\fontsize{6.3}{7.2}\selectfont Cross-task criteria met}};
\foreach \x in {2.16,2.98,3.80,4.62}
  \node[met, minimum width=.70cm] at (\x,-2.46) {\ding{51}};
\foreach \x in {5.44,6.26,7.08}
  \node[met, minimum width=.70cm] at (\x,-2.46) {\ding{51}};
\fill[barcolor] (7.78,-2.68) rectangle +(.18,.44);
\draw[barcolor!60!black, line width=.40pt, line join=miter] ([xshift=.20pt,yshift=.20pt]7.78,-2.68) rectangle ([xshift=-.20pt,yshift=-.20pt]7.96,-2.24);
\node[countlabel] at (9.88,-2.46) {14};
\node[countlabel] at (10.56,-2.46) {5.8\%};

\foreach \x/\yr in {11.43/2020,12.14/2021,12.85/2022,13.56/2023,14.27/2024,14.98/2025,15.69/2026}
  \node[font=\fontsize{6.3}{7.2}\selectfont, text=black!88] at (\x,.68) {\yr};
\node[yearcell, fill=white, text=black!30] at (11.43,0) {--};
\foreach \x/\v in {12.14/2,12.85/4,13.56/3,14.27/5,14.98/1,15.69/1}
  \node[yearcell, heatlow] at (\x,0) {\v};
\foreach \x/\v in {11.43/1,12.14/3}
  \node[yearcell, heatlow] at (\x,-.82) {\v};
\node[yearcell, heatmidlow] at (12.85,-.82) {6};
\foreach \x/\v in {13.56/14,15.69/14}
  \node[yearcell, heatmid] at (\x,-.82) {\v};
\foreach \x/\v in {14.27/21,14.98/23}
  \node[yearcell, heathigh] at (\x,-.82) {\v};
\node[yearcell, fill=white, text=black!30] at (11.43,-1.64) {--};
\foreach \x/\v in {12.14/1,12.85/5}
  \node[yearcell, heatlow] at (\x,-1.64) {\v};
\foreach \x/\v in {13.56/16,14.27/20}
  \node[yearcell, heatmid] at (\x,-1.64) {\v};
\node[yearcell, heatmax] at (14.98,-1.64) {52};
\node[yearcell, heathigh] at (15.69,-1.64) {35};
\foreach \x in {11.43,12.14,12.85,13.56,14.27}
  \node[yearcell, fill=white, text=black!30] at (\x,-2.46) {--};
\node[yearcell, heatlow] at (14.98,-2.46) {5};
\node[yearcell, heatmidlow] at (15.69,-2.46) {9};

\node[anchor=west, font=\fontsize{6.3}{7.2}\selectfont, text=intentaccent!90!black] at (1.90,-3.15) {\ding{51}};
\node[anchor=west, font=\fontsize{6.3}{7.2}\selectfont, text=black!88] at (2.17,-3.15) {Criterion supported};
\draw[black!60, line width=.55pt] (4.20,-3.15) -- (4.50,-3.15);
\draw[black!74, line width=1.25pt] (4.56,-3.28) -- (4.56,-3.02);
\node[anchor=west, font=\fontsize{6.3}{7.2}\selectfont, text=black!88] at (4.78,-3.15) {Assignment stops};
\node[anchor=west, font=\fontsize{6.3}{7.2}\selectfont, text=black!88] at (6.85,-3.15) {Blank: outside path};
\node[anchor=east, font=\fontsize{6.3}{7.2}\selectfont\bfseries, text=black!92] at (11.08,-3.15) {Year total};
\foreach \x/\v in {11.43/1,12.14/6,12.85/15,13.56/33,14.27/46,14.98/81,15.69/59}
  \node[font=\fontsize{6.3}{7.2}\selectfont\bfseries] at (\x,-3.15) {\v};
\end{scope}
\end{tikzpicture}%
}
\endgroup%
\caption{Four cumulative lifecycle reaches in the academic corpus ($N=241$). All seven lifecycle dimensions were assessed for every record. The reach test considers qualifying structure; whether a candidate forms an identifiable intent work product, persists across actions, and remains directly inspectable or revisable; and whether the same representation returns across tasks, remains changeable, and affects later behavior. The adjacent views report record counts and publication-year composition. Criteria accumulate from left to right; check marks indicate support in the source publication. A gray terminal bar marks the first criterion or group not fully supported; subsequent cells lie beyond the assigned reach. Fourteen records meet all criteria: 11 clearly represent intent, while three mix intent with broader user-profile, factual, or relational memory. In the year heatmap, a shared intensity scale encodes raw counts without normalizing within years; uneven sampling means the panel does not support prevalence claims.}
\Description{Four rows align Signal, Scaffold, Session, and Substrate across cumulative criteria, total record counts, and a publication-year heatmap. The criterion groups are Structure, Across actions, and Across tasks. Across actions covers an identifiable intent work product, persistence of that work product, and user control. A work product supports the user's task reasoning, not just preparation of a generation. Across tasks covers return, user change, and later effect. A check mark indicates a criterion supported by the publication. A gray terminal bar marks the first criterion or group not fully supported; blank cells lie beyond the assigned reach. Signal lacks support for qualifying structure. Scaffold meets the structure criterion but lacks support for the complete across-action combination. Session meets all across-action criteria but lacks support for the complete cross-task combination. Substrate meets all criteria. Counts are 16, 82, 129, and 14. Darker heatmap cells contain more records on one shared raw-count scale; exact values remain printed, and dashes mark zero counts. Eleven of the 14 Substrate records clearly represent intent; three mix intent with broader user-profile, factual, or relational memory.}
\label{fig:lifecycle-reaches}
\end{figure*}

The four cumulative reaches previewed in Figure~\ref{fig:grounded-lifecycle-reaches} summarize documented continuation within the seven-dimensional analysis (Table~\ref{tab:lifecycle-dimensions}). Figure~\ref{fig:lifecycle-reaches} shows the assignment rule and distribution across the 241 academic records. Each record is assigned the highest reach supported by one candidate representation. Long-lived content can remain at an earlier reach if evidence for identity or user control is missing. Capture, accumulation, traceability, and the intent--artifact relationship remain part of the analysis without adding further reach criteria.

\subsection{Lifecycle Reaches and Corpus Patterns}
\label{subsec:lifecycle-patterns}

\textbf{Signal: No Established Qualifying Structure ($N=16$).} These publications report intent capture without establishing qualifying structure. A request may remain available for rephrasing or resubmission while lacking separately addressable intent parts or relations. In \sys{FigurA11y}, authors can invoke assistance and accept or reject generated snippets~\cite{ref_76}; the documented control concerns the generated text.

\textbf{Scaffold: Structure without an Established Continuing Work Product ($N=82$).} These publications establish qualifying structure while leaving at least one condition for a continuing user-controlled intent work product unsupported. A template or parameter panel may remain editable while serving only to prepare generation; the availability of controls alone does not move it to Session. Other structures are recreated for each request, survive as output history, or persist without a direct user-control path. The \sys{Hierarchical Intent Memory Agent} (\sys{HIM-Agent}), for example, maintains an inferred profile; its paper documents no end-user path to inspect, correct, or remove it~\cite{lyu2026personalalign}.

\textbf{Session: A Continuing Intent Work Product without Full Cross-Task Evidence ($N = 129$).} Users can revisit the same intent representation across actions, inspect or revise it, and use it to reason about the task. \textit{Session} is the largest group, accounting for 53.5\% of the corpus. Many papers describe how users work with the representation during a task but do not report what happens afterward. Others describe longer retention without documenting all three conditions for Substrate: return, continued user control, and an effect on later work.

Examples include typed argument trees in \sys{VISAR}, spatial hierarchies in \sys{Sensecape}, behavioral principles in \sys{ConstitutionMaker}, and goal structures in \sys{IntentFlow}~\cite{ref_98,ref_80,ref_62,kim2026intentflow}. Within a task, users draw on these representations to decide how to organize an argument, which questions to pursue, how a chatbot should respond, or what a draft should achieve.

\textbf{Substrate: The Same Representation Returns, Remains Changeable, and Affects Later Work ($N = 14$; 11 clear intent cases).} \sys{Guaranteed Accounting for Agent Privacy} (\sys{GAAP}) stores revisable permission rules that constrain later tool calls and leave a disclosure log~\cite{stanley2026gaap}; \sys{TabClaw} and \sys{AutoSkill} retain reusable skill artifacts for later requests~\cite{cheng2026tabclaw,yang2026autoskill}. The other eight cases span reusable workflows, persistent presentation and interface specifications, collaborative policies, and maintained preference or goal models~\cite{li2025alloy,zeng2026reslide,kim2026relay,feng2026cocoa,kuo2026botender,kuo2025policycraft,liu2026reuseit,xu2025goals}. In each case, the paper identifies an intent representation that persists beyond one task, explains how users can change it, and shows it affecting behavior later.

The count follows a deliberately conservative semantic boundary. \sys{GUM} (\sys{Gumbo}), \sys{Knoll}, and \sys{RECALLbot} meet all Substrate criteria with stores that mix intent-bearing preferences, policies, or relational commitments with broader user-profile or factual knowledge~\cite{shaikh2025gum,zhao2025knoll,jiang2026recallbot}. These three mixed-memory cases join the 11 clear-intent records to make the total of 14. \sys{PersonaMail} separates saved persona--situation anchors from an Adaptive Stylebook updated through edits and explanations; maintenance must be assessed for each candidate rather than combining these paths~\cite{yao2026personamail}. \sys{IdeaBlocks} preserves and adapts intent blocks across projects through copying, which may create a representation with a distinct identity~\cite{choi2026ideablocks}. \sys{Intent Lenses} and four reified-command probes reported by Riche et al. persist reusable operators whose across-session lifetime is not clearly documented~\cite{ram2026intentlenses,riche2025instruments}. \sys{MemSlides} implements cross-job profile evolution that affects later behavior; direct user inspection and removal are not clearly documented~\cite{jin2026memslides}. Several inferred-profile systems have a similar maintenance gap: their papers document persistent preferences with limited evidence that people can inspect, correct, or remove them~\cite{lyu2026personalalign,abaza2026semanticautonomy}.

The raw-count heatmap in Figure~\ref{fig:lifecycle-reaches} places these counts in the context of the corpus's publication years. The 2020--2022 slices are small and mixed; Scaffold and Session jointly dominate from 2023, with Session largest in 2025--2026. Sampling is uneven: 2025--2026 contribute 140 of the 241 records, and 2026 is only partially observed. Cell intensity shows corpus composition on one shared count scale. These distributions describe our corpus, which draws mainly on human--computer interaction (HCI) and AI research. They do not establish a temporal increase in Session prevalence.

Across these reaches, the seven lifecycle dimensions provide a second view of the corpus. The intent--artifact relation records whether intent is consumed, stays linked to an artifact, or remains separately available. Transformability records the extent to which users can operate on intent. Because it also helps determine reach, the associations below describe patterns among the 241 records and do not independently validate the reaches.

Consumed, request-like relationships dominate Signal (14/16, 87.5\%). Non-consumed relationships, either coupled to an artifact or separately available, account for 58/82 Scaffold records (70.7\%), 120/129 Session records (93.0\%), and all 14 Substrate records. Transformability rises with reach: 2/16 Signal records (12.5\%), 56/82 Scaffold records (68.3\%), and every Session and Substrate record permits at least partial operations. The Scaffold cases are informative because transformability can be present without evidence that an operation acts on the same stable representation across actions.

Capture and traceability describe the beginning of this lifecycle and the history available afterward. Mixed interaction accounts for 207/241 records (85.9\%), rising from 6/16 Signal records (37.5\%) to 118/129 Session records (91.5\%). The publications do not establish traceability for any Signal record, 78/82 Scaffold records (95.1\%), 104/129 Session records (80.6\%), or 10/14 Substrate records (71.4\%). Across the corpus, structures for manipulating intent are much more common than records of where intent came from or how it changed.

Twenty-four records (10.0\%) combine full transformability with any traceability, including \sys{ImaginationVellum}, \sys{IntentFlow}, \sys{TabClaw}, and \sys{AutoSkill}~\cite{ref_imaginationvellum,kim2026intentflow,cheng2026tabclaw,yang2026autoskill}. Traceability does not determine reach assignment: even at Substrate, the ability to change a commitment and the support for understanding how it developed are distinct properties.

\subsection{The Task-Boundary Bottleneck}
\label{subsec:boundary}

Of the 143 records that meet all criteria for use across actions, 129 stop at Session and 14 also meet all three cross-task criteria for Substrate. In those 14 records, the same representation returns in later work, users can still change it, and it affects what happens next. Eleven of these representations clearly express intent. The other three mix intent with broader user-profile, factual, or relational memory. For a Session record, the label alone does not identify which cross-task condition lacks evidence. It also cannot distinguish a limitation of the system from a gap in the published account.

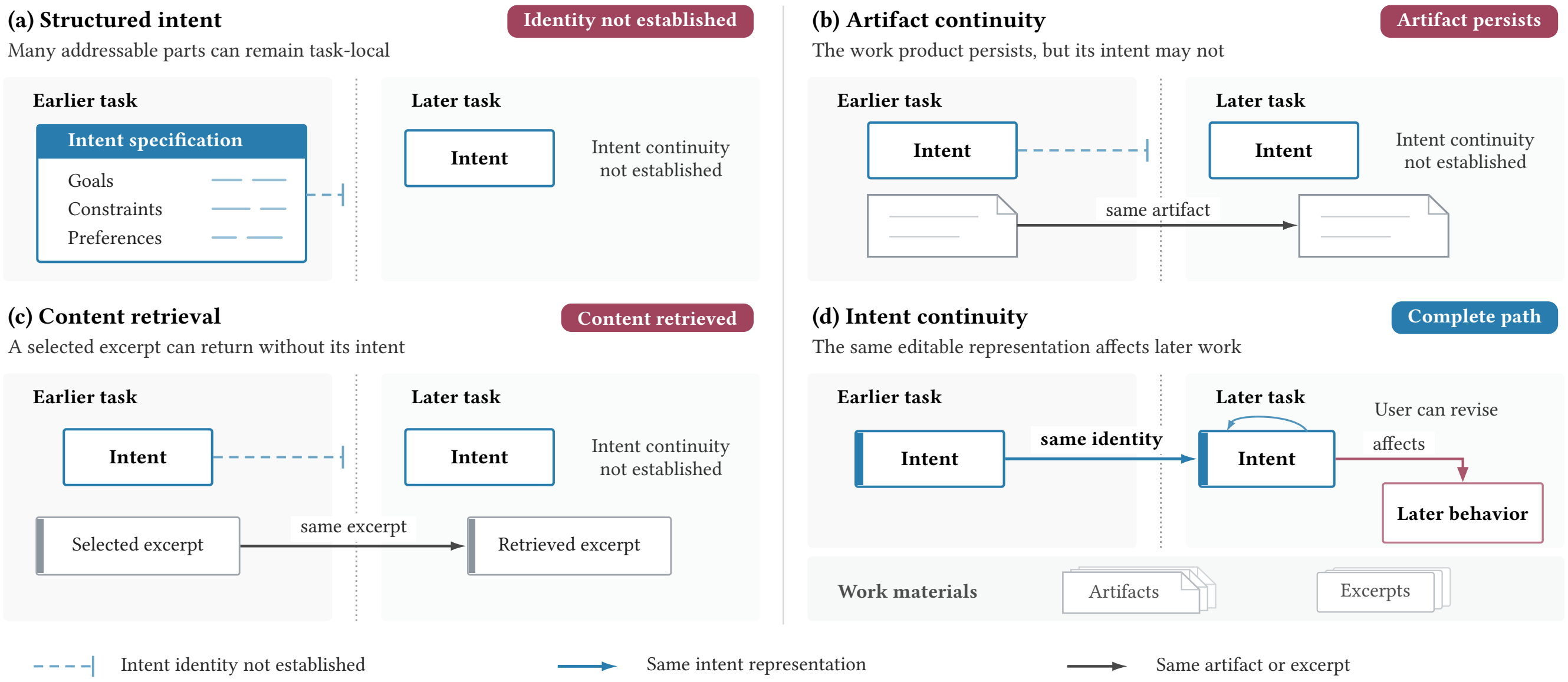
\begin{figure*}[t]
\centering
\resizebox{\linewidth}{!}{%
\begin{tikzpicture}[
  x=1cm,y=.97cm,font=\fontsize{6.3}{7.2}\selectfont,
  paneltitle/.style={anchor=west,font=\fontsize{7.4}{8.3}\selectfont\bfseries,text=black},
  panelsubtitle/.style={anchor=west,font=\fontsize{6.5}{7.4}\selectfont,text=black!80},
  tasklabel/.style={anchor=west,font=\fontsize{6.3}{7.2}\selectfont\bfseries,text=black},
  intentbox/.style={draw=intentaccent,fill=white,rounded corners=.8pt,minimum width=1.65cm,
    minimum height=.62cm,inner xsep=4pt,inner ysep=3pt,align=center,line width=.75pt,text=black,
    font=\fontsize{6.5}{7.4}\selectfont\bfseries},
  contenttoken/.style={draw=systemaccent!60,fill=white,rounded corners=.7pt,minimum height=.64cm,
    inner xsep=5pt,inner ysep=3pt,align=center,line width=.52pt,text=black!88},
  effecttoken/.style={draw=useaccent!72,fill=white,rounded corners=.7pt,minimum height=.66cm,
    inner xsep=4.5pt,inner ysep=3pt,align=center,line width=.62pt,text=black,
    font=\fontsize{6.3}{7.2}\selectfont\bfseries},
  statusfail/.style={draw=useaccent,fill=useaccent,rounded corners=3pt,inner xsep=5pt,
    inner ysep=2pt,font=\fontsize{6.3}{7.0}\selectfont\bfseries,text=white},
  statuspass/.style={draw=intentaccent,fill=intentaccent,rounded corners=3pt,inner xsep=5pt,
    inner ysep=2pt,font=\fontsize{6.3}{7.0}\selectfont\bfseries,text=white},
  edgecaption/.style={fill=white,inner xsep=3pt,inner ysep=1.4pt,outer sep=0pt,text=black!84},
  objectcontinuity/.style={-{Latex[length=1.8mm,width=1.05mm]},draw=black!72,line width=.84pt},
  identityunknown/.style={draw=intentaccent!68,densely dashed,line width=.72pt},
  evidenceend/.style={draw=intentaccent!68,line width=.72pt},
  unknowntxt/.style={align=center,font=\normalfont\fontsize{6.3}{7.2}\selectfont,text=black!80},
  identityknown/.style={-{Latex[length=1.9mm,width=1.1mm]},draw=intentaccent,line width=.92pt},
  latereffect/.style={-{Triangle[length=1.7mm,width=1.2mm]},draw=useaccent!90,line width=.78pt}
]
\path[use as bounding box] (0,-.02) rectangle (17.65,7.85);
\draw[black!16,line width=.45pt] (8.86,.70) -- (8.86,7.80);

\begin{scope}[shift={(0,4.50)}]
  \node[paneltitle] at (.12,3.12) {(a) Structured intent};
  \node[panelsubtitle] at (.12,2.77) {Many addressable parts can remain task-local};
  \node[statusfail,anchor=east] at (8.53,3.12) {Identity not established};
  \fill[systemaccent!4,rounded corners=1.5pt] (.18,.14) rectangle (3.84,2.48);
  \fill[systemaccent!3,rounded corners=1.5pt] (4.39,.14) rectangle (8.60,2.48);
  \draw[black!40,densely dotted,line width=.55pt] (4.11,.14) -- (4.11,2.48);
  \node[tasklabel] at (.40,2.22) {Earlier task};
  \node[tasklabel] at (4.61,2.22) {Later task};

  \draw[draw=intentaccent,fill=white,rounded corners=1pt,line width=.75pt]
    (.56,.36) rectangle (3.55,1.93);
  \fill[intentaccent] (.56,1.55) rectangle (3.55,1.93);
  \node[anchor=west,font=\fontsize{6.3}{7.0}\selectfont\bfseries,text=white]
    at (.79,1.74) {Intent specification};
  \node[anchor=west,text=black!86] at (.79,1.30) {Goals};
  \node[anchor=west,text=black!86] at (.79,.97) {Constraints};
  \node[anchor=west,text=black!86] at (.79,.64) {Preferences};
  \foreach \xa/\xb/\y in {2.51/2.83/1.30,2.96/3.32/1.30,
                           2.51/2.92/.97,3.05/3.32/.97,
                           2.51/2.77/.64,2.90/3.28/.64}{
    \draw[intentaccent!48,line width=.72pt,line cap=round] (\xa,\y) -- (\xb,\y);
  }
  \coordinate (rich-earlier) at (3.55,1.13);
  \draw[identityunknown] (rich-earlier) -- (3.96,1.13);
  \draw[evidenceend] (3.96,1.00) -- (3.96,1.26);
  \node[intentbox] (rich-intent-later) at (5.48,1.55) {Intent};
  \node[unknowntxt] at (7.50,1.55) {Intent continuity\\not established};
\end{scope}

\begin{scope}[shift={(8.95,4.50)}]
  \node[paneltitle] at (.12,3.12) {(b) Artifact continuity};
  \node[panelsubtitle] at (.12,2.77) {The work product persists, but its intent may not};
  \node[statusfail,anchor=east] at (8.53,3.12) {Artifact persists};
  \fill[systemaccent!4,rounded corners=1.5pt] (.18,.14) rectangle (3.84,2.48);
  \fill[systemaccent!3,rounded corners=1.5pt] (4.39,.14) rectangle (8.60,2.48);
  \draw[black!40,densely dotted,line width=.55pt] (4.11,.14) -- (4.11,2.48);
  \node[tasklabel] at (.40,2.22) {Earlier task};
  \node[tasklabel] at (4.61,2.22) {Later task};

  \node[intentbox] (artifact-intent-earlier) at (1.68,1.64) {Intent};
  \draw[identityunknown] (artifact-intent-earlier.east) -- (3.96,1.64);
  \draw[evidenceend] (3.96,1.51) -- (3.96,1.77);
  \node[intentbox] (artifact-intent-later) at (5.48,1.64) {Intent};
  \node[unknowntxt] at (7.50,1.64) {Intent continuity\\not established};
  \draw[draw=systemaccent!72,fill=white,line width=.58pt]
    (.85,.42) -- (.85,1.13) -- (2.29,1.13) -- (2.51,.91) -- (2.51,.42) -- cycle;
  \draw[draw=systemaccent!55,line width=.45pt] (2.29,1.13) -- (2.29,.91) -- (2.51,.91);
  \foreach \y/\w in {.88/.99,.65/.78}{\draw[systemaccent!34,line width=.45pt] (1.09,\y) -- ++(\w,0);}
  \coordinate (artifact-earlier) at (2.51,.78);
  \draw[draw=systemaccent!72,fill=white,line width=.58pt]
    (5.65,.42) -- (5.65,1.13) -- (7.09,1.13) -- (7.31,.91) -- (7.31,.42) -- cycle;
  \draw[draw=systemaccent!55,line width=.45pt] (7.09,1.13) -- (7.09,.91) -- (7.31,.91);
  \foreach \y/\w in {.88/.99,.65/.78}{\draw[systemaccent!34,line width=.45pt] (5.89,\y) -- ++(\w,0);}
  \coordinate (artifact-later) at (5.65,.78);
  \draw[objectcontinuity] (artifact-earlier) -- node[above=1.5pt,edgecaption]
    {same artifact} (artifact-later);
\end{scope}

\begin{scope}[shift={(0,.60)}]
  \node[paneltitle] at (.12,3.62) {(c) Content retrieval};
  \node[panelsubtitle] at (.12,3.27) {A selected excerpt can return without its intent};
  \node[statusfail,anchor=east] at (8.53,3.62) {Content retrieved};
  \fill[systemaccent!4,rounded corners=1.5pt] (.18,.14) rectangle (3.84,2.98);
  \fill[systemaccent!3,rounded corners=1.5pt] (4.39,.14) rectangle (8.60,2.98);
  \draw[black!40,densely dotted,line width=.55pt] (4.11,.14) -- (4.11,2.98);
  \node[tasklabel] at (.40,2.72) {Earlier task};
  \node[tasklabel] at (4.61,2.72) {Later task};

  \node[intentbox] (content-intent-earlier) at (1.68,2.02) {Intent};
  \draw[identityunknown] (content-intent-earlier.east) -- (3.96,2.02);
  \draw[evidenceend] (3.96,1.89) -- (3.96,2.15);
  \node[intentbox] (content-intent-later) at (5.48,2.02) {Intent};
  \node[unknowntxt] at (7.50,2.02) {Intent continuity\\not established};
  \node[contenttoken,minimum width=2.26cm] (content-earlier) at (1.68,1.00) {Selected excerpt};
  \fill[systemaccent!72] (.56,.69) rectangle (.63,1.31);
  \node[contenttoken,minimum width=2.26cm] (content-later) at (6.48,1.00) {Retrieved excerpt};
  \fill[systemaccent!72] (5.36,.69) rectangle (5.43,1.31);
  \draw[objectcontinuity] (content-earlier.east) --
    node[above=1.5pt,edgecaption] {same excerpt}
    (content-later.west);
\end{scope}

\begin{scope}[shift={(8.95,.60)}]
  \node[paneltitle] at (.12,3.62) {(d) Intent continuity};
  \node[panelsubtitle] at (.12,3.27) {The same editable representation affects later work};
  \node[statuspass,anchor=east] at (8.53,3.62) {Complete path};
  \fill[systemaccent!4,rounded corners=1.5pt] (.18,.98) rectangle (3.84,2.98);
  \fill[systemaccent!3,rounded corners=1.5pt] (4.39,.98) rectangle (8.60,2.98);
  \draw[black!40,densely dotted,line width=.55pt] (4.11,.98) -- (4.11,2.98);
  \node[tasklabel] at (.40,2.72) {Earlier task};
  \node[tasklabel] at (4.61,2.72) {Later task};

  \node[intentbox] (substrate-earlier) at (1.54,2.00) {Intent};
  \node[intentbox,minimum width=1.50cm] (substrate-later) at (5.29,2.00) {Intent};
  \fill[intentaccent] (.72,1.70) rectangle (.80,2.30);
  \fill[intentaccent] (4.55,1.70) rectangle (4.63,2.30);
  \draw[identityknown] (substrate-earlier.east) -- node[above=1.5pt,edgecaption,
    text=black,font=\fontsize{6.3}{7.2}\selectfont\bfseries] {same identity} (substrate-later.west);
  \draw[-{Latex[length=1.3mm,width=.85mm]},draw=intentaccent!82,line width=.58pt]
    (5.74,2.31) .. controls (5.63,2.52) and (4.95,2.52) .. (4.84,2.31);
  \node[anchor=west,text=black!80] at (6.38,2.57) {User can revise};
  \node[effecttoken,minimum width=1.70cm] (later-behavior) at (7.47,1.38) {Later behavior};
  \draw[latereffect] (substrate-later.east) --
    node[above=1.5pt,edgecaption,text=black!80] {affects}
    (7.47,2.00) -- (later-behavior.north);

  \fill[systemaccent!5,rounded corners=1.5pt] (.18,.14) rectangle (8.60,.88);
  \node[tasklabel,text=black!70] at (.40,.49) {Work materials};
  \foreach \dx/\dy/\shade in {.18/.06/28,.09/.03/36}{
    \draw[draw=systemaccent!\shade,fill=white,line width=.42pt]
      ({3.02+\dx},{.23+\dy}) -- ({3.02+\dx},{.70+\dy}) --
      ({4.34+\dx},{.70+\dy}) -- ({4.54+\dx},{.50+\dy}) --
      ({4.54+\dx},{.23+\dy}) -- cycle;
    \draw[draw=systemaccent!\shade,line width=.38pt]
      ({4.34+\dx},{.70+\dy}) -- ({4.34+\dx},{.50+\dy}) --
      ({4.54+\dx},{.50+\dy});
  }
  \draw[draw=systemaccent!45,fill=white,line width=.50pt]
    (3.02,.23) -- (3.02,.70) -- (4.34,.70) -- (4.54,.50) -- (4.54,.23) -- cycle;
  \draw[draw=systemaccent!38,line width=.40pt] (4.34,.70) -- (4.34,.50) -- (4.54,.50);
  \node[text=black!70,inner sep=0pt] at (3.70,.485) {Artifacts};
  \foreach \dx/\dy/\shade in {.18/.06/28,.09/.03/36}{
    \draw[draw=systemaccent!\shade,fill=white,rounded corners=.7pt,line width=.42pt]
      ({5.85+\dx},{.25+\dy}) rectangle ({7.15+\dx},{.69+\dy});
  }
  \node[draw=systemaccent!45,fill=white,rounded corners=.7pt,
    minimum width=1.30cm,minimum height=.44cm,inner xsep=3pt,
    inner ysep=2pt,text=black!70] at (6.50,.47) {Excerpts};
\end{scope}

\draw[identityunknown] (.52,.22) -- (1.18,.22);
\draw[evidenceend] (1.18,.10) -- (1.18,.34);
\node[anchor=west,text=black!84] at (1.38,.22) {Intent identity not established};
\draw[identityknown] (6.35,.22) -- (7.03,.22);
\node[anchor=west,text=black!84] at (7.23,.22) {Same intent representation};
\draw[objectcontinuity] (12.02,.22) -- (12.70,.22);
\node[anchor=west,text=black!84] at (12.90,.22) {Same artifact or excerpt};
\end{tikzpicture}%
}
\caption{\textbf{The task-boundary bottleneck.} Structure, artifact persistence, and content retrieval (a--c) alone do not establish intent continuity. In (d), the same representation remains editable and affects later behavior across tasks, satisfying Substrate. Gray paths in (b,c) track content, not intent identity.}
\Description{A two-by-two comparison uses three visual layers in each panel: pale task-context fields separated by a dotted boundary, concrete object drawings, and a foreground continuity path with a filled status capsule using white text. Panel titles and badges share one row, with subtitles and task headings on separate rows. The rose capsules read Identity not established in a, Artifact persists in b, and Content retrieved in c; the blue capsule in d reads Complete path. The labels describe the evidence followed in each panel, not the system's entire capability. Panel a shows a padded intent-specification card containing goals, constraints, and preferences; its short dashed evidence trace ends with a cap before the task boundary. Panels a, b, and c all use the same upright-text note that intent continuity is not established. Panels a, b, and c each include an independent later-task Intent node beside the continuity note. No line connects it to the earlier intent, and the absence of that connection indicates unestablished continuity rather than an absence of later intent. Panels b and c retain the capped trace for earlier intent. Their solid gray arrows follow the document artifact and retrieved excerpt, respectively, not intent identity. The caps mark the limit of documented evidence, not deletion or impossibility of continuity. Panel d separates the intent timeline from work materials. Its upper section has two complete regions labeled Earlier task and Later task. A blue same-identity arrow follows the intent representation across the task boundary; the later task also contains a user-revision loop and a rose elbow arrow to later behavior. Below both task regions is one horizontal gray area labeled Work materials. A folded-document stack labeled Artifacts and a stack of short rounded cards labeled Excerpts sit side by side. Each has a labeled foreground object and a few faint offset backing sheets. The backing sheets indicate an unspecified collection, not an exact count, temporal order, or version history. Neither collection is drawn inside the other, copied into before/after counterparts, or connected by an identity arrow. The task-boundary line stops above the material area. Only the intent trajectory carries the cross-task identity claim. A legend distinguishes unestablished intent identity using a capped dashed trace, established same-representation identity, and artifact or excerpt continuity.}
\label{fig:boundary-bottleneck}
\end{figure*}

Figure~\ref{fig:boundary-bottleneck} isolates the cross-task test from the earlier criteria in Figure~\ref{fig:lifecycle-reaches}. Panel (a) leaves later return unestablished despite rich working structure. Panels (b) and (c) follow an artifact or retrieved content without establishing the identity of later intent as the same earlier representation. Panel (d) establishes continuing intent identity, user change, and later effect; an artifact and excerpt may accompany it. These trajectories can overlap within a system, and Substrate does not require decoupling intent from its artifact.

\textbf{Rich working state.} \sys{ConstitutionMaker} maintains editable principles and \sys{IntentTagger} maintains atomic tags across generation calls~\cite{ref_62,ref_28}. \sys{VISAR} supports manipulation of a typed argument tree, while \sys{Sensecape} combines topic-canvas hierarchies with two-dimensional node graphs~\cite{ref_98,ref_80}. Later authoring-session return is not documented for \sys{ConstitutionMaker}, \sys{IntentTagger} remains within one task, \sys{VISAR}'s backend leaves user-facing continuity unestablished, and \sys{Sensecape} was evaluated in 20-minute sessions.

\textbf{Artifact persistence.} Versioned code, for example, can return in later work even when the higher-level goals and rationale are newly expressed. Figure~\ref{fig:boundary-bottleneck}(b) therefore follows artifact identity separately from intent identity: a later task can act on the same artifact without establishing that the earlier intent representation returned.

\begingroup\emergencystretch=\baselineskip
\textbf{Long-term retrieval.} \sys{Memolet} stores visible conversation-derived objects, supports later search and reference, and lets users organize them in a sandbox~\cite{yen2024memolet}. These operations support reuse of conversational content; the full combination of continuing intent identity, direct revision, and later effect remains unestablished. \sys{Gumbo} supports proposition-level revision and adding, editing, or deleting retained state~\cite{shaikh2025gum}. Its maintained attributes mix personalization knowledge with intent-bearing material, which places it among the mixed-memory cases. This classification preserves the semantic boundary between knowledge about a person and a commitment that directs work. Figure~\ref{fig:boundary-bottleneck}(c) separates content retrieval from continuing intent identity.
\par\endgroup

\textbf{Continuing intent identity.} The 11 clear-intent cases at Substrate share the pattern in Figure~\ref{fig:boundary-bottleneck}(d). The same representation guides a later task, and users can still revise or withdraw it. Examples include the permission rules enforced by \sys{GAAP}, the workflows saved in \sys{ALLOY}, and the versioned skills in \sys{AutoSkill}~\cite{stanley2026gaap,li2025alloy,yang2026autoskill}.

We follow the intent representation even when it remains part of an artifact. Reuse raises a further question: who wrote or approved the content the system acts on?

A user may have written the content, selected an AI proposal, or accepted a system inference. These routes leave different evidence of what the person endorsed. Choosing a suggestion that fits the current task need not mean wanting it to guide later work. A retained representation can lose that distinction if it preserves only the resulting content. Understanding its origins helps a returning user reconsider whether the earlier approval still applies, including whether the system supplied choices the person never explicitly endorsed.

In \sys{IntentTagger}, the mean participant-level share of active tags selected from system suggestions was 73.5\%~\cite{ref_28}, indicating that system suggestions supplied much of the active tag set. The selection identifies a suggestion accepted for that task, without establishing that the user wants it to guide future tasks.

In \sys{ConstitutionMaker}, 45 of 95 principles began from system-generated rationales selected by users; the others began from user-written rationales, response rewrites, or manual principle entry~\cite{ref_62}. When a principle begins with a selected rationale, reusing only the principle could obscure the reasoning the user endorsed.

The model can also define the choices. In \sys{Luminate}, the design space dimensions (e.g., Genre, Setting, Tone) are entirely LLM-generated from the user's initial prompt~\cite{suh2024luminate}. Users can add custom dimensions; the interface does not support deleting the model-generated ones. The system thus defines the initial axes along which the user explores. Exploring within this space does not establish that the user separately approved every model-generated dimension.

A system can retain authored content alongside accepted suggestions and choices supplied by the model. At reuse, provenance would need to distinguish them so a person can reconsider what they endorsed and whether that earlier choice still reflects their goals.

\section{Tracing Intent into Later Use}
\label{sec:connecting-lifecycle-representation}

Section~\ref{sec:findings} distinguishes continuing intent from retained artifacts or retrieved content. Its closing examples also show how an intent representation can combine user-written requirements with accepted proposals and choices supplied by the system. If this content is used again, what does the later operation actually use, and whose earlier choices does it carry forward? We therefore move from a record's highest supported reach to the particular representation involved, examining its content, organization, and role in the later operation.

For illustration, imagine a team keeping a document that lists requirements for a report, such as including a plain-language summary, while saving earlier revisions. This is a versioned specification: its clauses state individual requirements, and dependencies link requirements that rely on one another. An impact check can identify other parts of the work affected by a clause revision. If a paper reports that users reopen and revise the same document after a break, it supports return and continued user control. Copying its wording into a new document may preserve meaning and lineage while creating a distinct object. These observations answer different questions about one path: what can be addressed, which operation uses it, and whether the object used later is the one that was maintained.

Figure~\ref{fig:analysis-framework} illustrates this connection through meeting rule \#17. Its time constraint and afternoon preference are organized as named attributes, forming a representation profile. The system's later check enforces the rule by blocking 10:30 while allowing 14:00. This capability requires a documented checking mechanism. Section~\ref{sec:representation-vocabulary} develops the vocabulary for comparing such profiles and system support across lifecycles. Following rule \#17 links these descriptions: accepting a proposed change from 10:00 to 11:00 changes the rule against which a later 10:30 option is checked. A stored rule, an edit control, and a checker listed as separate features would leave that linkage open. The example makes explicit which maintained state participates in the later decision.

The cases in Section~\ref{sec:cross-dimensional-reading} address two questions. \emph{Representation in Use} asks how the system uses a representation in later work and what that operation changes or produces. \emph{Representation Continuity} asks whether the same representation persists across actions and task boundaries. A system can retain a rule without applying it, or apply a new rule derived from the original. In each case, we ask who supplied or approved the content, who can maintain it, and which later uses are authorized.

\section{Intent Representations and System Support}
\label{sec:representation-vocabulary}

A system's own label is often insufficient to describe an intent representation: a plan, preference, or memory can take several forms. Appearance can also mislead. A list of independent suggestions and a list of executable steps may look alike, although users choose among alternatives in one and order affects execution in the other.

Our vocabulary separates these levels. \emph{Semantic roles} describe what represented content expresses, and \emph{structural forms} describe relations among its addressable parts. Together they form a representation profile. \emph{Operational capabilities} describe mechanisms the system demonstrably supports through that representation. Labels within each group can combine; a representation profile alone does not establish a capability.

Table~\ref{tab:representation-taxonomies} provides a diagnostic question, corpus anchor, and common non-example for each category.

\begin{table*}[t]
\centering
\caption{Definitions and diagnostic criteria for representation profiles (semantic roles and structural forms) and system-supported capabilities. Each category has a diagnostic question, corpus anchor, and non-example. Labels are non-exclusive and examples do not indicate prevalence.}
\label{tab:representation-taxonomies}
\scriptsize
\setlength{\tabcolsep}{5pt}
\renewcommand{\arraystretch}{1.08}
\begin{tabularx}{\textwidth}{@{}>{\raggedright\arraybackslash}p{.16\textwidth}>{\raggedright\arraybackslash}p{.20\textwidth}>{\raggedright\arraybackslash}p{.37\textwidth}>{\raggedright\arraybackslash}X@{}}
\toprule
\multicolumn{4}{@{}l@{}}{{\setlength{\fboxsep}{2.2pt}%
\colorbox{roleaccent!7}{\makebox[\dimexpr\textwidth-2\fboxsep\relax][l]{\color{black}\roleiconmark\enspace\textbf{Representation profile: semantic roles}}}}} \\
\addlinespace[1pt]
{\color{black}\textbf{Role}} &
{\color{black}\textbf{Plain-language test}} &
{\color{black}\textbf{Concrete corpus anchor}} &
  {\color{black}\textbf{Common non-example}} \\
\midrule
  {\color{roleaccent!92!black}\textbf{Goal}}\taxgloss{Result to bring about} &
Does the content state a result or state of affairs to bring about? &
\sys{IntentFlow} keeps a high-level writing goal visible while users refine lower-level intent and generated text~\cite{kim2026intentflow}. &
A request that invokes an action without stating the result sought. \\
\addlinespace[2pt]
  {\color{roleaccent!92!black}\textbf{Request}}\taxgloss{Current action to perform} &
Does the content ask the system to perform the current operation or produce the current response? &
\sys{DirectGPT} attaches a natural-language instruction to a selected object and executes it in the current editing operation~\cite{ref_55}. &
A durable behavioral commitment meant to guide later operations. \\
\addlinespace[2pt]
  {\color{roleaccent!92!black}\textbf{Preference}}\taxgloss{Favored acceptable option} &
Does the content favor one acceptable quality, priority, or direction over another? &
\sys{ReLay} saves a person's ordering and visibility choices as a domain preference that can influence the layout of later pages~\cite{kim2026relay}. &
A condition that every acceptable result must satisfy. \\
\addlinespace[2pt]
  {\color{roleaccent!92!black}\textbf{Constraint}}\taxgloss{Condition that must hold} &
Would violating the content make an action or result unacceptable? &
\sys{ReSlide} represents audience, presentation-time, and section-emphasis requirements that guide slide generation and revision~\cite{zeng2026reslide}. &
A favored quality that remains negotiable among otherwise acceptable results. \\
\addlinespace[2pt]
  {\color{roleaccent!92!black}\textbf{Plan}}\taxgloss{Organized course of action} &
Does the content organize a course of action toward an outcome? &
\sys{Cocoa} maintains an ordered research plan whose steps users can assign, execute, revise, and re-execute~\cite{feng2026cocoa}. &
A post hoc activity log that records what happened but does not orient what should happen. \\
\addlinespace[2pt]
  {\color{roleaccent!92!black}\textbf{Interpretive support}}\taxgloss{Reason or interpretation} &
Does the content explain, justify, or qualify another orientation or commitment? &
\sys{PleaSQLarify} externalizes system-proposed interpretations of an ambiguous query so the user can confirm or repair what the query is intended to mean~\cite{chan2026pleasqlarify}. &
A free-standing fact retained as context but unrelated to an orientation or commitment. \\
\addlinespace[2pt]
  {\color{roleaccent!92!black}\textbf{Reusable specification}}\taxgloss{Guidance for repeated use} &
Is the content intended to guide more than one operation, target, or task? &
\sys{AutoSkill} maintains requirements and procedures in inspectable \texttt{SKILL.md} artifacts that can guide later requests~\cite{yang2026autoskill}. &
Content addressed only to the current operation, with no represented purpose beyond it. \\
\specialrule{.6pt}{4pt}{2pt}
\multicolumn{4}{@{}l@{}}{{\setlength{\fboxsep}{2.2pt}%
\colorbox{formaccent!7}{\makebox[\dimexpr\textwidth-2\fboxsep\relax][l]{\color{black}\formiconmark\enspace\textbf{Representation profile: structural forms}}}}} \\
\addlinespace[1pt]
{\color{black}\textbf{Form and schema}} &
{\color{black}\textbf{Plain-language test}} &
{\color{black}\textbf{Concrete corpus anchor}} &
  {\color{black}\textbf{Common non-example}} \\
\midrule
  {\color{formaccent!92!black}\textbf{Named attributes}}\par
  $\{k_i\mapsto v_i\}$ &
Can one value be targeted through a stable name? &
\sys{PersonaMail} stores factor configurations under separately named Persona and Situation anchors that users can save and apply to future messages~\cite{yao2026personamail}. &
A label printed beside otherwise opaque prompt text. \\
  {\color{formaccent!92!black}\textbf{Item set}}\par
  $\{x_1,\ldots,x_n\}$ &
Can items be added, removed, or selected while their order remains irrelevant? &
\sys{IdeaBlocks} keeps independent Exploration Blocks available as alternatives before users chain selected blocks into a path~\cite{choi2026ideablocks}. &
A sequence in which position changes meaning or action. \\
  {\color{formaccent!92!black}\textbf{Ordered sequence}}\par
  $x_1\prec\cdots\prec x_n$ &
Would reordering components change reasoning or execution? &
\sys{Cocoa} exposes a shared, ordered plan whose steps users can add, edit, delete, assign, execute, and re-execute~\cite{feng2026cocoa}. &
A numbered display whose order has no consequence. \\
  {\color{formaccent!92!black}\textbf{Nested structure}}\par
  $\operatorname{parent}(c_i)=p$ &
Does a parent--child relation define decomposition, refinement, or scope? &
\sys{IntentFlow} organizes a high-level goal into lower-level intent items and their editable dimensions~\cite{kim2026intentflow}. &
Visual indentation with no parent--child semantics. \\
  {\color{formaccent!92!black}\textbf{Typed relations}}\par
  $x\xrightarrow{\rho}y$ &
Do named relation types change how connected items are checked or interpreted? &
\sys{Semantic Commit} links addressable clauses through semantic dependencies, so an edit can invoke conflict and impact analysis~\cite{vaithilingam2025semanticcommit}. &
Decorative or untyped connecting lines. \\
  {\color{formaccent!92!black}\textbf{Spatial arrangement}}\par
  {\itshape position, extent, proximity} &
Would moving or resizing a component change its target, meaning, or scope? &
\sys{ImaginationVellum} lets users reposition tags on a canvas; location, extent, and proximity determine which region later generation should follow~\cite{ref_imaginationvellum}. &
A canvas used only to arrange controls or outputs. \\
\specialrule{.6pt}{4pt}{2pt}
\multicolumn{4}{@{}l@{}}{{\setlength{\fboxsep}{2.2pt}%
\colorbox{capaccent!7}{\makebox[\dimexpr\textwidth-2\fboxsep\relax][l]{\color{black}\capiconmark\enspace\textbf{System-supported capabilities: mechanisms implemented through the representation}}}}} \\
\addlinespace[1pt]
{\color{black}\textbf{System capability}} &
{\color{black}\textbf{Plain-language test}} &
{\color{black}\textbf{Concrete corpus anchor}} &
  {\color{black}\textbf{Common non-example}} \\
\midrule
  {\color{capaccent!92!black}\textbf{Rule enforcement}}\taxgloss{Checks and handles violations} &
Can the system check a represented rule against a target and accept, block, or modify an action or result? &
\sys{VeriPlan} checks user-authored planning rules against candidate plans and exposes violations that can make a plan unacceptable~\cite{lee2025veriplan}. &
A textual rule or preference that is displayed but never checked against an action or result. \\
  {\color{capaccent!92!black}\textbf{Procedure execution}}\taxgloss{Invokes represented steps} &
Can the system invoke an action or change state through a represented step, condition, or transition? &
\sys{ReUseIt} applies represented workflow actions, condition checks, and fallback guards on later sites and tasks~\cite{liu2026reuseit}. &
A generated plan that describes steps but is not the object through which the system invokes them. \\
  {\color{capaccent!92!black}\textbf{Memory operations}}\taxgloss{Retrieves and updates retained units} &
Can the system retrieve and update a retained unit under a defined precedence rule? &
\sys{ReLay} retrieves saved domain preferences on later pages, lets users revise or reset them, and gives them precedence over a general inferred mode~\cite{kim2026relay}. &
An archived file, transcript, or latent profile without a distinguishable retained unit and defined use. \\
\bottomrule
\end{tabularx}
\end{table*}

\subsection{Representation Profiles}

A representation profile comprises two sets of labels: semantic roles and structural forms. A system might store the entire briefing prompt in Figure~\ref{fig:grounded-lifecycle-reaches} as one instruction. We can identify its semantic role as a \emph{Request} without assigning it a structural form. To count the request as structured in the lifecycle analysis, we need evidence that the system can address individual requirements separately. Figure~\ref{fig:grounded-lifecycle-reaches}(B) illustrates this distinction with separate \textit{Audience} and \textit{Caution} fields.

Alongside the profile, we record contextual metadata: whose intent the content claims to express, whether a user wrote it or the system inferred it, and how strongly it can affect later behavior. Reusable specification denotes intended scope across operations, targets, or tasks; observed return still needs lifecycle evidence.

This organization follows compositional classification in visualization and interaction research, where cases are described through combinations of dimensions~\cite{card1997structure,chi2000taxonomy,brehmer2013multilevel,schulz2013design,yi2007interaction}. We normalize source terminology by grouping structural descriptions that share a defining relation among addressable components. Each example anchors that relation or a supported mechanism; other instances of the category may look different.

\subsubsection{Semantic Roles}

A semantic role captures the orientation or commitment expressed by represented content. Table~\ref{tab:representation-taxonomies} separates seven roles through the work that content does. A goal states a desired result, whereas a request asks the system to perform the current operation or produce the current response. A preference favors otherwise acceptable alternatives; a constraint sets a condition whose violation makes an action or result unacceptable. A plan organizes a course of action, and a reusable specification guides multiple operations, targets, or tasks. Interpretive support explains, justifies, or qualifies another orientation or commitment. Free-standing factual context remains outside this boundary.

\sys{ReLay}'s saved domain preference illustrates the levels~\cite{kim2026relay}. Preference is its semantic role, and named attributes describe its structure. The system supports memory operations through user revision, later-page retrieval, and precedence over inferred browsing intent. The same orientation could appear as a rule or graph node, so role determines neither form nor system support. Roles can also combine: a reusable policy can guide multiple tasks and constrain their actions.

\subsubsection{Structural Forms}

A structural form captures which components the system can address separately and which relations organize them. The first three forms in Table~\ref{tab:representation-taxonomies} can all appear as lists or fields, so their behavior helps resolve the ambiguity. \sys{PersonaMail}'s factors are named attributes because users can target each value through a stable name. \sys{IdeaBlocks}' alternatives form an item set while users compare and select them. \sys{Cocoa}'s plan is an ordered sequence because moving a collection step before synthesis changes what evidence is available to later execution~\cite{yao2026personamail,choi2026ideablocks,feng2026cocoa}.

Other forms likewise require meaning beyond visible layout. \sys{IntentFlow}'s child items refine a high-level goal, forming a nested structure~\cite{kim2026intentflow}. \sys{Semantic Commit} links clauses in a written specification through typed dependencies. Editing a clause can trigger conflict and impact analysis~\cite{vaithilingam2025semanticcommit}. \sys{ImaginationVellum} uses a tag's position, extent, and proximity to determine the region that generation should follow~\cite{ref_imaginationvellum}. Forms may combine within one object, and a system may contain several differently organized representations; a case-level claim must identify the object being followed.

\subsection{System-Supported Capabilities}

An operational capability is a system-level claim about behavior supported through an identified representation. We examine three recurring capabilities: rule enforcement, procedure execution, and memory operations. These categories are not exhaustive. In \sys{PolicyCraft}, for example, students vote on a policy they have revised together (Section~\ref{sec:cross-dimensional-reading}).

For enforcement, the system must check a represented rule and accept, block, or modify an action or result. Procedure execution requires actions or state changes invoked through represented steps, conditions, or transitions. Memory requires a distinguishable retained unit with defined retrieval, update, and precedence behavior. An enforcement label identifies implemented checking and violation handling; it does not certify their accuracy or guarantee compliance. Likewise, the memory test concerns how a retained unit is selected, changed, and given precedence; storage alone leaves those relations unspecified.

The two levels meet in the operations a system implements. In \sys{Cocoa}, step identity and precedence make particular parts of the plan available for selection, reordering, and assignment~\cite{feng2026cocoa}. Procedure execution additionally requires the system to invoke those represented steps. A dependency checker can likewise use typed relations to identify relevant links, while its implementation determines how a change affects connected items.

The distinction also makes control claims testable. A system that promises to forget a saved preference should stop retrieving it. Disabling a preference should stop the system from applying it. A visible status or editable field alone cannot establish those effects.

An editable representation can also contain a suggestion the user has yet to accept. \sys{PleaSQLarify}'s query interpretations are system proposals that users may confirm or repair~\cite{chan2026pleasqlarify}. Treating each proposal as a user commitment would misrepresent its source. An inferred preference can likewise acquire the apparent status of an authored decision if its source, confidence, or override status is lost.

\FloatBarrier

\section{Case Analysis}
\label{sec:cross-dimensional-reading}
\label{sec:diagnostic-contrasts}

We offer an analytical framework for examining and comparing how human--AI systems carry represented intent into later work. It connects a representation's content and form with the operations that use it, while examining who can maintain it and what authorizes that use. A designer could use these connections to specify which later operations an edit or withdrawal should affect. An implementation audit or evaluation could then check whether those operations use the revised representation or stop using it. The six cases illustrate two analytical applications: tracing documented continuation paths and comparing related systems to assess which continuation claims their reported evidence supports. These cases analyze published accounts; the framework's usefulness in design and evaluation practice remains to be studied.

Three of the 11 clear-intent Substrate records illustrate continuing paths, sharing the same cross-task reach while varying role, form, artifact relation, maintainer, and mechanism of later effect. We then place each alongside a related system or probe to examine which relations the published evidence does and does not support.

\subsection{Illustrative Cases}

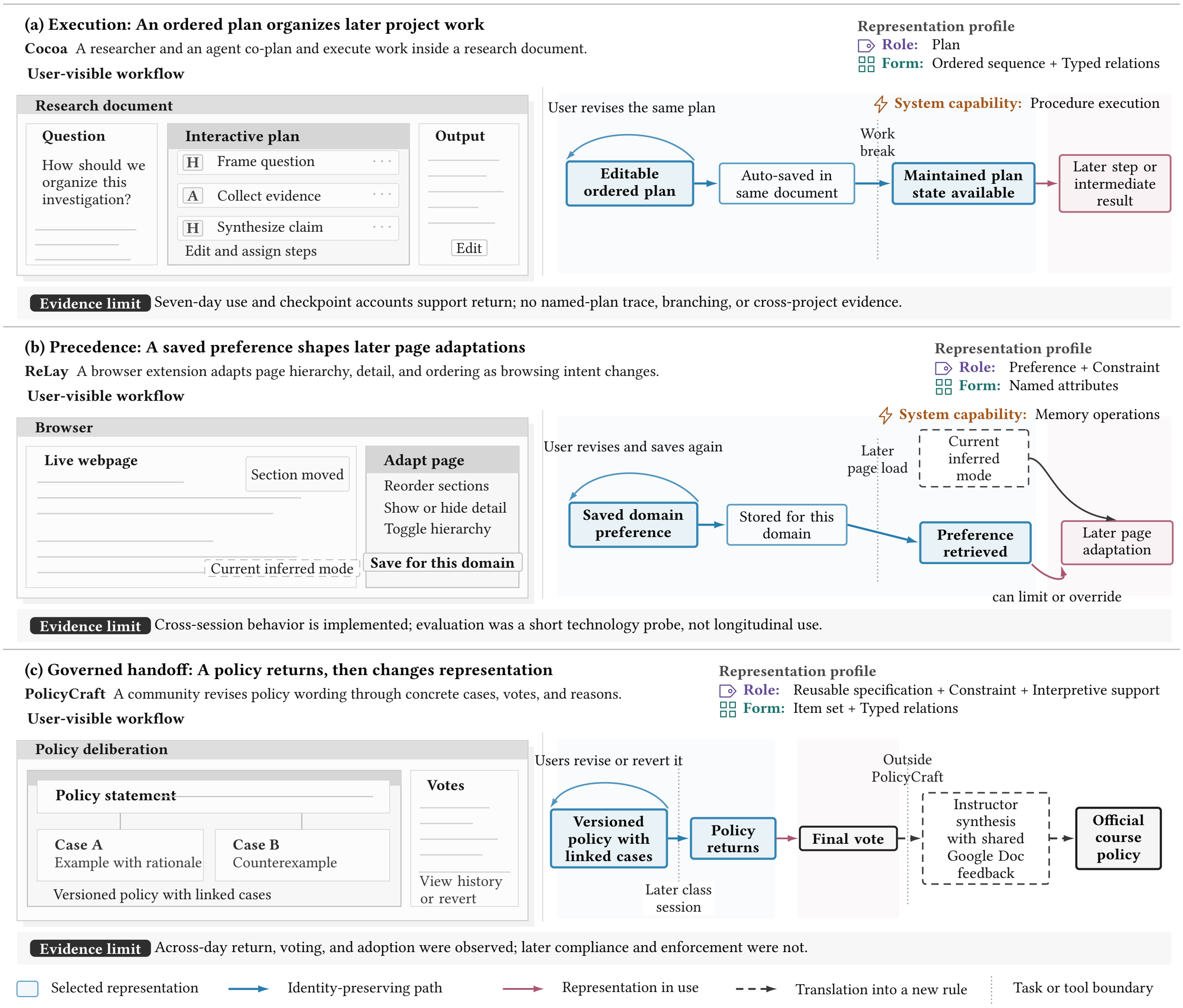
\begin{figure*}[t]
\centering
\resizebox{\linewidth}{!}{%
\begin{tikzpicture}[
  x=1cm,y=1cm,font=\fontsize{6.3}{7.0}\selectfont,
  fx-title/.style={anchor=west,font=\footnotesize\bfseries,text=black!98},
  fx-sub/.style={anchor=west,font=\fontsize{6.3}{7.0}\selectfont,text=black!92},
  fx-stage/.style={anchor=west,font=\fontsize{6.4}{7.0}\selectfont\bfseries,text=black!94},
  fx-profile/.style={anchor=north east,align=right,draw=none,fill=none,
    inner xsep=0pt,inner ysep=0pt,font=\fontsize{6.3}{7.0}\selectfont,text=black!96},
  fx-ui/.style={draw=black!20,fill=black!1,rounded corners=0pt,line width=.40pt},
  fx-region/.style={draw=black!16,fill=black!1,rounded corners=0pt,line width=.30pt},
  fx-ui-focus/.style={draw=black!25,fill=black!3,rounded corners=0pt,
    line width=.44pt,text=black!88},
  fx-tracked/.style={draw=intentaccent!94,fill=intentaccent!10,rounded corners=1.2pt,
    line width=.88pt,text=black!98,align=center,inner xsep=3pt,
    inner ysep=2.5pt,font=\fontsize{6.3}{7.0}\selectfont\bfseries},
  fx-continuity/.style={draw=intentaccent!76,fill=intentaccent!3,rounded corners=1.2pt,
    line width=.66pt,text=black!98,align=center,inner xsep=3pt,inner ysep=2.5pt},
  fx-operation/.style={draw=useaccent!82,fill=useaccent!7,rounded corners=1.2pt,
    line width=.70pt,text=black!98,align=center,inner xsep=3pt,inner ysep=2.5pt},
  fx-systemstate/.style={draw=black!76,densely dashed,fill=white,rounded corners=1.2pt,
    line width=.56pt,text=black!90,align=center,inner xsep=3pt,inner ysep=2.5pt},
  fx-governance/.style={draw=black!88,fill=black!3,rounded corners=1.2pt,
    line width=.78pt,text=black!96,align=center,inner xsep=3pt,inner ysep=2.5pt,
    font=\fontsize{6.3}{7.0}\selectfont\bfseries},
  fx-translationnode/.style={draw=black!76,densely dashed,fill=white,rounded corners=1.2pt,
    line width=.62pt,text=black!94,align=center,inner xsep=3pt,inner ysep=2.5pt},
  fx-authority/.style={draw=black!90,fill=black!4,rounded corners=1.2pt,
    line width=.86pt,text=black!98,align=center,inner xsep=3pt,inner ysep=2.5pt,
    font=\fontsize{6.3}{7.0}\selectfont\bfseries},
  fx-same/.style={-{Latex[length=1.75mm,width=1.05mm]},draw=intentaccent,line width=.86pt},
  fx-maintain/.style={-{Latex[length=1.45mm,width=.9mm]},draw=intentaccent!82,line width=.65pt},
  fx-effect/.style={-{Latex[length=1.55mm,width=.95mm]},draw=black!78,line width=.66pt},
  fx-use/.style={-{Latex[length=1.60mm,width=.98mm]},draw=useaccent!90,line width=.72pt},
  fx-translate/.style={-{Latex[length=1.65mm,width=1mm]},draw=black!78,
    densely dashed,line width=.78pt},
  fx-boundary/.style={draw=black!40,densely dotted,line width=.52pt},
  fx-evidence/.style={anchor=west,align=left,font=\fontsize{6.5}{7.2}\selectfont,text=black!98}
]
\path[use as bounding box] (0,0) rectangle (17.10,14.60);

\begin{scope}[shift={(0,9.78)}]
\begin{scope}[yscale=1.07]
  \draw[draw=black!28,line width=.48pt] (.12,4.32) -- (16.98,4.32);
  \node[fx-title] at (.32,4.03) {(a) Execution: An ordered plan organizes later project work};
  \node[fx-sub] at (.32,3.71) {\textbf{Cocoa}\enspace A researcher and an agent co-plan and execute work inside a research document.};
  \node[fx-stage] at (.36,3.40) {User-visible workflow};
  \draw[draw=black!13,line width=.45pt] (7.85,.68) -- (7.85,3.21);

  \fill[intentaccent!3,rounded corners=1.2pt] (8.06,.72) rectangle (14.92,3.12);
  \fill[useaccent!3,rounded corners=1.2pt] (15.08,.72) rectangle (16.86,3.12);
  \node[fx-profile] at (16.70,4.13) {\representationprofile
    {Plan}{Ordered sequence + Typed relations}};
  \node[anchor=east,inner sep=0pt] at (16.70,2.98)
    {\systemcapability{Procedure execution}};

  \fill[black!5] (.41,.61) rectangle (7.73,3.02);
  \draw[fx-ui] (.32,.69) rectangle (7.64,3.10);
  \fill[black!13] (.33,2.85) rectangle (7.63,3.09);
  \node[anchor=west,font=\fontsize{6.3}{7.0}\selectfont\bfseries,text=black!92] at (.47,2.97) {Research document};

  \draw[fx-region] (.45,.83) rectangle (2.33,2.72);
  \node[anchor=west,font=\fontsize{6.3}{7.0}\selectfont\bfseries,text=black!92] at (.57,2.54) {Question};
  \node[anchor=north west,align=left,text width=1.48cm,font=\fontsize{6.3}{7.0}\selectfont,text=black!88] at (.57,2.35) {How should we organize this investigation?};
  \foreach \yy/\ww in {1.30/1.45,1.10/1.20,.90/1.37}
    \draw[draw=black!18,line width=.55pt] (.58,\yy) -- ++(\ww,0);

  \draw[fx-ui-focus] (2.48,.83) rectangle (5.94,2.72);
  \fill[black!16] (2.48,2.38) rectangle (5.94,2.72);
  \node[anchor=west,font=\fontsize{6.5}{7.2}\selectfont\bfseries,text=black!94] at (2.62,2.54) {Interactive plan};
  \foreach \yy/\tag/\lab in {2.20/H/Frame question,1.76/A/Collect evidence,1.32/H/Synthesize claim}{
    \draw[draw=black!15,fill=black!1,rounded corners=.8pt,line width=.30pt] (2.62,\yy-.16) rectangle (5.79,\yy+.16);
    \node[draw=black!24,fill=black!3,rounded corners=.6pt,minimum width=.28cm,
      minimum height=.22cm,inner sep=0pt,font=\fontsize{6.3}{7.0}\selectfont\bfseries,
      text=black!72] at (2.84,\yy) {\tag};
    \node[anchor=west,font=\fontsize{6.3}{7.0}\selectfont,text=black!90] at (3.08,\yy) {\lab};
    \node[font=\fontsize{6.3}{7.0}\selectfont,text=black!38] at (5.57,\yy) {$\cdots$};
  }
  \node[anchor=west,font=\fontsize{6.3}{7.0}\selectfont,text=black!88] at (2.62,1.00) {Edit and assign steps};

  \draw[fx-region] (6.08,.83) rectangle (7.51,2.72);
  \node[anchor=west,font=\fontsize{6.3}{7.0}\selectfont\bfseries,text=black!92] at (6.20,2.54) {Output};
  \foreach \yy/\ww in {2.23/1.02,2.02/.84,1.81/1.08,1.60/.72,1.39/.96}
    \draw[draw=black!18,line width=.5pt] (6.21,\yy) -- ++(\ww,0);
  \node[draw=black!24,fill=white,rounded corners=.7pt,inner xsep=2pt,inner ysep=1pt,
    font=\fontsize{6.3}{7.0}\selectfont,text=black!90] at (6.80,1.06) {Edit};

  \node[fx-tracked,text width=1.60cm] (fx-cocoa-plan) at (9.10,1.92) {Editable\\ordered plan};
  \node[fx-continuity,text width=1.72cm] (fx-cocoa-saved) at (11.35,1.92) {Auto-saved in\\same document};
  \node[fx-tracked,text width=1.82cm] (fx-cocoa-return) at (13.88,1.92) {Maintained plan\\state available};
  \node[fx-operation,text width=1.38cm] (fx-cocoa-later) at (16.05,1.92) {Later step or\\intermediate result};
  \draw[fx-boundary] (12.65,.91) -- (12.65,2.77);
  \node[anchor=north,font=\fontsize{6.3}{7.0}\selectfont,text=black!90,align=center] at (12.65,2.77) {Work\\break};
  \draw[fx-same] (fx-cocoa-plan.east) -- (fx-cocoa-saved.west);
  \draw[fx-same] (fx-cocoa-saved.east) -- (fx-cocoa-return.west);
  \draw[fx-use] (fx-cocoa-return.east) -- (fx-cocoa-later.west);
  \draw[fx-maintain] (fx-cocoa-plan.north east) .. controls (9.63,2.67) and (8.62,2.67) .. (fx-cocoa-plan.north west);
  \node[anchor=south,align=center,font=\fontsize{6.3}{7.0}\selectfont,text=black!96]
    at (9.13,2.72) {User revises the same plan};
  \fill[black!3,rounded corners=.8pt] (.32,.10) rectangle (16.86,.54);
  \node[fill=black!82,rounded corners=2pt,anchor=west,inner xsep=4pt,inner ysep=1.2pt,
    font=\fontsize{6.3}{7.0}\selectfont\bfseries,text=white] at (.50,.32) {Evidence limit};
  \node[fx-evidence] at (2.18,.32) {Seven-day use and checkpoint accounts support return; no named-plan trace, branching, or cross-project evidence.};
\end{scope}
\end{scope}

\begin{scope}[shift={(0,5.16)}]
\begin{scope}[yscale=1.07]
  \draw[draw=black!28,line width=.48pt] (.12,4.32) -- (16.98,4.32);
  \node[fx-title] at (.32,4.03) {(b) Precedence: A saved preference shapes later page adaptations};
  \node[fx-sub] at (.32,3.71) {\textbf{ReLay}\enspace A browser extension adapts page hierarchy, detail, and ordering as browsing intent changes.};
  \node[fx-stage] at (.36,3.40) {User-visible workflow};
  \draw[draw=black!13,line width=.45pt] (7.85,.68) -- (7.85,3.21);

  \fill[intentaccent!3,rounded corners=1.2pt] (8.06,.72) rectangle (14.92,3.12);
  \fill[useaccent!3,rounded corners=1.2pt] (15.08,.72) rectangle (16.86,3.12);
  \node[fx-profile] at (16.70,4.13) {\representationprofile
    {Preference + Constraint}{Named attributes}};
  \node[anchor=east,inner sep=0pt] at (16.70,3.13)
    {\systemcapability{Memory operations}};

  \fill[black!5] (.41,.61) rectangle (7.73,3.02);
  \draw[fx-ui] (.32,.69) rectangle (7.64,3.10);
  \fill[black!13] (.33,2.85) rectangle (7.63,3.09);
  \node[anchor=west,font=\fontsize{6.3}{7.0}\selectfont\bfseries,text=black!92] at (.47,2.97) {Browser};
  \draw[fx-region] (.45,.83) rectangle (5.18,2.72);
  \node[anchor=west,font=\fontsize{6.3}{7.0}\selectfont\bfseries,text=black!92] at (.60,2.52) {Live webpage};
  \foreach \yy/\ww in {2.24/2.10,2.03/3.78,1.82/3.38,1.45/2.52,1.24/3.72,1.03/3.05}
    \draw[draw=black!18,line width=.55pt] (.61,\yy) -- ++(\ww,0);
  \draw[draw=black!14,fill=black!2,rounded corners=.8pt] (3.60,2.12) rectangle (5.08,2.58);
  \node[font=\fontsize{6.3}{7.0}\selectfont,text=black!90] at (4.34,2.35) {Section moved};

  \draw[fx-ui-focus] (5.32,.83) rectangle (7.51,2.72);
  \fill[black!16] (5.32,2.36) rectangle (7.51,2.72);
  \node[anchor=west,font=\fontsize{6.5}{7.2}\selectfont\bfseries,text=black!94] at (5.46,2.52) {Adapt page};
  \node[anchor=west,font=\fontsize{6.3}{7.0}\selectfont,text=black!90] at (5.47,2.20) {Reorder sections};
  \node[anchor=west,font=\fontsize{6.3}{7.0}\selectfont,text=black!90] at (5.47,1.90) {Show or hide detail};
  \node[anchor=west,font=\fontsize{6.3}{7.0}\selectfont,text=black!90] at (5.47,1.60) {Toggle hierarchy};
  \node[draw=black!24,fill=black!3,rounded corners=.8pt,inner xsep=3pt,inner ysep=1.4pt,
    font=\fontsize{6.3}{7.0}\selectfont\bfseries,text=black!94] at (6.42,1.17) {Save for this domain};
  \node[draw=black!25,densely dashed,fill=white,rounded corners=.8pt,inner xsep=2.5pt,inner ysep=1.2pt,
    font=\fontsize{6.3}{7.0}\selectfont,text=black!90] at (4.12,1.09) {Current inferred mode};

  \node[fx-tracked,text width=1.62cm] (fx-relay-pref) at (9.15,1.67) {Saved domain\\preference};
  \node[fx-continuity,text width=1.50cm] (fx-relay-store) at (11.35,1.67) {Stored for this\\domain};
  \node[fx-tracked,text width=1.37cm] (fx-relay-retrieve) at (14.05,1.43) {Preference\\retrieved};
  \node[fx-operation,text width=1.38cm] (fx-relay-adapt) at (16.08,1.43) {Later page\\adaptation};
  \node[fx-systemstate,text width=1.35cm,font=\fontsize{6.3}{7.0}\selectfont] (fx-relay-mode) at (14.03,2.56) {Current inferred\\mode};
  \draw[fx-boundary] (12.65,.91) -- (12.65,2.84);
  \node[anchor=north,font=\fontsize{6.3}{7.0}\selectfont,text=black!90,align=center] at (12.65,2.84) {Later\\page load};
  \draw[fx-same] (fx-relay-pref.east) -- (fx-relay-store.west);
  \draw[fx-same] (fx-relay-store.east) -- (fx-relay-retrieve.west);
  \draw[fx-use] (fx-relay-retrieve.south east) .. controls (15.10,.91) and (15.34,.91) .. (fx-relay-adapt.south west);
  \node[anchor=north,font=\fontsize{6.3}{7.0}\selectfont,text=black!96] at (15.22,.89) {can limit or override};
  \draw[fx-effect] (fx-relay-mode.east) .. controls (15.10,2.55) and (15.18,1.88) .. (fx-relay-adapt.north);
  \draw[fx-maintain] (fx-relay-pref.north east) .. controls (9.64,2.47) and (8.64,2.47) .. (fx-relay-pref.north west);
  \node[anchor=south,align=center,font=\fontsize{6.3}{7.0}\selectfont,text=black!96]
    at (9.15,2.50) {User revises and saves again};
  \fill[black!3,rounded corners=.8pt] (.32,.10) rectangle (16.86,.54);
  \node[fill=black!82,rounded corners=2pt,anchor=west,inner xsep=4pt,inner ysep=1.2pt,
    font=\fontsize{6.3}{7.0}\selectfont\bfseries,text=white] at (.50,.32) {Evidence limit};
  \node[fx-evidence] at (2.18,.32) {Cross-session behavior is implemented; evaluation was a short technology probe, not longitudinal use.};
\end{scope}
\end{scope}

\begin{scope}[shift={(0,.54)}]
\begin{scope}[yscale=1.07]
  \draw[draw=black!28,line width=.48pt] (.12,4.32) -- (16.98,4.32);
  \node[fx-title] at (.32,4.03) {(c) Governed handoff: A policy returns, then changes representation};
  \node[fx-sub] at (.32,3.71) {\textbf{PolicyCraft}\enspace A community revises policy wording through concrete cases, votes, and reasons.};
  \node[fx-stage] at (.36,3.40) {User-visible workflow};
  \draw[draw=black!13,line width=.45pt] (7.85,.68) -- (7.85,3.21);

  \fill[intentaccent!3,rounded corners=1.2pt] (8.06,.72) rectangle (11.18,3.12);
  \fill[useaccent!3,rounded corners=1.2pt] (11.50,.72) rectangle (12.96,3.12);
  \node[fx-profile] at (16.70,4.13) {\representationprofile
    {Reusable specification + Constraint + Interpretive support}
    {Item set + Typed relations}};

  \fill[black!5] (.41,.61) rectangle (7.73,3.02);
  \draw[fx-ui] (.32,.69) rectangle (7.64,3.10);
  \fill[black!13] (.33,2.85) rectangle (7.63,3.09);
  \node[anchor=west,font=\fontsize{6.3}{7.0}\selectfont\bfseries,text=black!92] at (.47,2.97) {Policy deliberation};
  \draw[fx-ui-focus] (.47,.88) rectangle (5.82,2.70);
  \fill[black!16] (.47,2.50) rectangle (5.82,2.70);
  \draw[fx-region] (.61,2.13) rectangle (5.66,2.57);
  \node[anchor=west,font=\fontsize{6.5}{7.2}\selectfont\bfseries,text=black!94] at (.76,2.35) {Policy statement};
  \draw[draw=black!21,line width=.5pt] (2.30,2.35) -- (5.42,2.35);
  \draw[fx-region] (.61,1.22) rectangle (2.99,1.91);
  \draw[fx-region] (3.16,1.22) rectangle (5.66,1.91);
  \node[anchor=west,font=\fontsize{6.3}{7.0}\selectfont\bfseries,text=black!82] at (.75,1.71) {Case A};
  \node[anchor=west,font=\fontsize{6.3}{7.0}\selectfont,text=black!78] at (.75,1.45) {Example with rationale};
  \node[anchor=west,font=\fontsize{6.3}{7.0}\selectfont\bfseries,text=black!82] at (3.30,1.71) {Case B};
  \node[anchor=west,font=\fontsize{6.3}{7.0}\selectfont,text=black!78] at (3.30,1.45) {Counterexample};
  \draw[draw=black!30,line width=.42pt] (1.80,2.13) -- (1.80,1.91);
  \draw[draw=black!30,line width=.42pt] (4.40,2.13) -- (4.40,1.91);
  \node[anchor=west,font=\fontsize{6.3}{7.0}\selectfont,text=black!90] at (.73,1.02) {Versioned policy with linked cases};

  \draw[fx-region] (5.96,.88) rectangle (7.50,2.70);
  \node[anchor=west,font=\fontsize{6.3}{7.0}\selectfont\bfseries,text=black!92] at (6.08,2.50) {Votes};
  \foreach \yy/\ww in {2.20/1.00,1.99/.76,1.78/1.12,1.57/.90}
    \draw[draw=black!18,line width=.5pt] (6.09,\yy) -- ++(\ww,0);
  \draw[draw=black!20,line width=.4pt] (6.07,1.34) -- (7.39,1.34);
  \node[anchor=west,align=left,text width=1.24cm,inner sep=0pt,
    font=\fontsize{6.3}{7.0}\selectfont,text=black!78] at (6.09,1.11) {View history\\or revert};

  \node[fx-tracked,text width=1.45cm] (fx-policy-state) at (8.80,1.79) {Versioned policy with\\linked cases};
  \node[fx-tracked,text width=1.00cm] (fx-policy-return) at (10.58,1.79) {Policy\\returns};
  \node[fx-governance,text width=1.18cm] (fx-policy-decision) at (12.23,1.79) {Final vote};
  \node[fx-translationnode,text width=1.60cm] (fx-policy-synth) at (14.20,1.79) {Instructor synthesis\\with shared\\Google~Doc feedback};
  \node[fx-authority,text width=1.00cm] (fx-policy-official) at (16.10,1.79) {Official\\course policy};
  \draw[fx-boundary] (9.80,.91) -- (9.80,2.79);
  \node[anchor=north,fill=white,inner sep=1pt,font=\fontsize{6.3}{7.0}\selectfont,
    text=black!90,align=center] at (9.80,1.22) {Later class\\session};
  \draw[fx-boundary] (13.08,.91) -- (13.08,2.79);
  \node[anchor=north,font=\fontsize{6.3}{7.0}\selectfont,text=black!90,align=center] at (13.08,3.03) {Outside\\PolicyCraft};
  \draw[fx-same] (fx-policy-state.east) -- (fx-policy-return.west);
  \draw[fx-use] (fx-policy-return.east) -- (fx-policy-decision.west);
  \draw[fx-translate] (fx-policy-decision.east) -- (fx-policy-synth.west);
  \draw[fx-translate] (fx-policy-synth.east) -- (fx-policy-official.west);
  \draw[fx-maintain] (fx-policy-state.north east) .. controls (9.34,2.63) and (8.26,2.63) .. (fx-policy-state.north west);
  \node[anchor=south,align=center,font=\fontsize{6.3}{7.0}\selectfont,text=black!96]
    at (8.80,2.66) {Users revise or revert it};
  \fill[black!3,rounded corners=.8pt] (.32,.10) rectangle (16.86,.54);
  \node[fill=black!82,rounded corners=2pt,anchor=west,inner xsep=4pt,inner ysep=1.2pt,
    font=\fontsize{6.3}{7.0}\selectfont\bfseries,text=white] at (.50,.32) {Evidence limit};
  \node[fx-evidence] at (2.18,.32) {Across-day return, voting, and adoption were observed; later compliance and enforcement were not.};
\end{scope}
\end{scope}

\node[draw=intentaccent!82,fill=intentaccent!6,rounded corners=1pt,minimum width=.30cm,
  minimum height=.22cm,inner sep=0pt] at (.47,.30) {};
\node[anchor=west,font=\fontsize{6.3}{7.0}\selectfont,text=black!94] at (.70,.30) {Selected representation};
\draw[fx-same] (3.35,.30) -- (3.95,.30);
\node[anchor=west,font=\fontsize{6.3}{7.0}\selectfont,text=black!94] at (4.09,.30) {Identity-preserving path};
\draw[fx-use] (7.28,.30) -- (7.88,.30);
\node[anchor=west,font=\fontsize{6.3}{7.0}\selectfont,text=black!94] at (8.02,.30) {Representation in use};
\draw[fx-translate] (10.62,.30) -- (11.22,.30);
\node[anchor=west,font=\fontsize{6.3}{7.0}\selectfont,text=black!94] at (11.36,.30) {Translation into a new rule};
\draw[fx-boundary] (14.28,.09) -- (14.28,.51);
\node[anchor=west,font=\fontsize{6.3}{7.0}\selectfont,text=black!94] at (14.48,.30) {Task or tool boundary};
\end{tikzpicture}%
}
\caption{\textbf{Three routes from an intent representation to later work.}
\sys{Cocoa}~\cite{feng2026cocoa}, \sys{ReLay}~\cite{kim2026relay}, and
\sys{PolicyCraft}~\cite{kuo2025policycraft} are purposefully selected Substrate cases.
Each row traces one representation from a reconstructed interface into later
work. The note below each row states what the study documented and what it left open. Purple and teal indicate the representation's role
and form; separate orange labels name system capabilities documented through it.
An absent capability label does not imply absent interaction or later effects.
Pale grayscale identifies the system view; blue identifies representations and
continuity paths; dark rose identifies later operations and targets; and dark
solid or dashed outlines distinguish governance and translation.}
\Description{A full-width figure contains three equal horizontal rows for
Cocoa, ReLay, and PolicyCraft. In each row, a pale grayscale, window-like reconstructed interface appears
on the left and a path following one highlighted state appears on the right.
At the upper right of each row, a Representation profile heading groups purple
Role and teal Form labels with black values. Separate orange System capability
labels above the analytical paths identify Cocoa's procedure execution and
ReLay's memory operations and preference-conditioned adaptation. PolicyCraft's path has no
capability label; its documented voting and adoption remain visible.
The Cocoa interface is a research document with an embedded editable plan and
step-output sidebar. The same in-place plan block remains addressable in the
auto-saved project after a work break and organizes later human and agent steps.
Field participants described building on earlier checkpoints, although the source
does not provide an event-level named-plan trace. The ReLay interface is a
webpage with a browser sidebar. User changes are saved as a domain preference,
retrieved on a later page load, and used alongside a separate current inferred
browsing mode. The PolicyCraft interface is a policy page with linked cases,
votes, reasons, and history. Its versioned policy crosses a later-class-session
boundary before the final vote, then follows a dashed translation path through
instructor synthesis and shared Google Doc
feedback before becoming a new official course-rule representation. Short notes under the rows
bound the evidence to a seven-day project deployment, an implemented mechanism
evaluated in a short probe, and observed adoption without later enforcement. A
bottom legend distinguishes the selected representation, identity-preserving continuation,
Representation in Use, translation into a new rule, and task or tool boundaries.}
\label{fig:continuing-intent-routes}
\end{figure*}

Figure~\ref{fig:continuing-intent-routes} follows three representations into later work. The cases show how different objects and operations can support continuation, while identifying the limits of the reported evidence.

\textbf{\sys{Cocoa}.} An editable plan can continue by remaining part of an ongoing project. In \sys{Cocoa}, the selected research plan is an embedded block in an auto-saved shared document~\cite{feng2026cocoa}. The plan has the \roleterm{Plan} role and combines \formterm{Ordered sequence} with \formterm{Typed relations}. \sys{Cocoa} provides \capterm{Procedure execution} through it. A researcher can compare proposed plans, select one, and edit, add, delete, reorder, or assign its steps. Execution or re-execution through the selected plan affects a later step or intermediate result. The researcher retains maintenance authority through editing and assignment, while the document carries the plan across a work break. During a seven-day deployment, participants revisited workspaces and described using earlier steps and outputs as checkpoints while building on or reshaping plans. This supports Substrate through project-bound return, user change, and later effect. The source provides neither a stable plan identifier nor an event-level reopening trace, and does not establish return frequency, branching, cross-project reuse, or plan-history navigation.

\textbf{\sys{ReLay}.} A saved preference can shape later artifacts while remaining separately addressable. \sys{ReLay} distinguishes an explicit preference saved for a browsing domain, such as e-commerce, from a transient inferred browsing mode~\cite{kim2026relay}. The preference combines \roleterm{Preference} and \roleterm{Constraint} using \formterm{Named attributes}; \sys{ReLay} supports \capterm{Memory operations} through this entry. In a sidebar, a person reorders sections, shows or hides content, and saves or resets those choices for a domain. When adapting a later page, \sys{ReLay} inserts the saved preference into the prompt as a natural-language constraint. The preference can limit or override the effect of the newly inferred browsing mode. The reported prompt conditioning supports later influence; it does not establish the checking and violation handling required for \capterm{Rule enforcement}. The entry remains separate from any one page, scoped to one actor and domain. Future-page and future-session retrieval, together with sidebar revision, resaving, reset, and feature overrides, support the Substrate assignment. The 90-minute technology probe with ten participants does not establish how people incorporate the system into ongoing work, use version histories, or manage stale preferences over time.

\textbf{\sys{PolicyCraft}.} A shared policy can be revised within a tool and later inform a separately maintained course rule. \sys{PolicyCraft} maintains a versioned policy object that students revisit and revise across required use periods separated by a day~\cite{kuo2025policycraft}. The policy combines \roleterm{Reusable specification} and \roleterm{Constraint}, with linked reasons providing \roleterm{Interpretive support}; \formterm{Item set} and \formterm{Typed relations} connect separately addressable cases, judgments, reasons, votes, and revisions. Students cast a final vote on the maintained policy, changing the collective decision state. Across-day return, collective maintenance, and voting support the Substrate assignment \emph{before} it leaves the tool. Instructors then synthesize selected policies in a shared Google Doc, students comment on the revised text, and instructors adopt an official course rule. This descendant has a different identity, maintainer, and institutional authority, with an attributable lineage back to the community policy. Adoption was observed; later compliance, adjudication, and enforcement were not. We use \emph{institutional standing} for authorization to apply a policy beyond the tool, such as an instructor's adoption of a course rule. Institutional standing is assessed separately from operational capabilities and lifecycle reach.

\subsection{Diagnostic Comparisons}

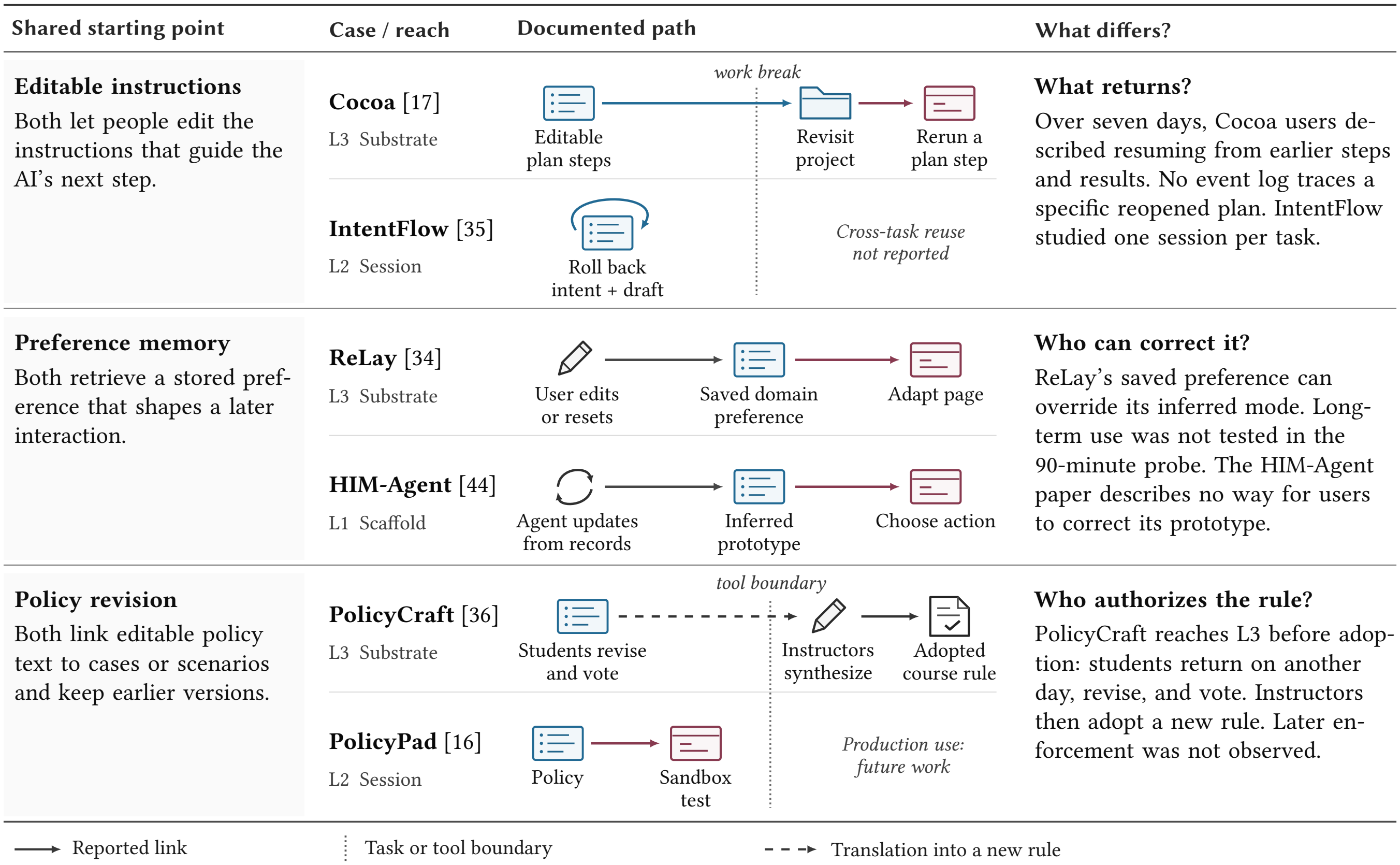
\begin{figure*}[t]
\centering
\begingroup
\newcommand{\mState}[2]{%
  \begin{scope}[shift={(#1,#2)}]
  \path[draw=intentaccent!85!black,fill=intentaccent!6,rounded corners=.9pt,line width=.72pt]
    (-9,-6) rectangle (9,6);
  \foreach \y/\len in {-3/4,0/6,3/2}
    {\fill[intentaccent!85!black] (-6,\y) circle (.58pt);
     \draw[intentaccent!80!black,line width=.58pt] (-3.8,\y)--(\len,\y);}
  \end{scope}}
\newcommand{\mFolder}[2]{%
  \begin{scope}[shift={(#1,#2)}]
  \path[draw=intentaccent!80!black,fill=intentaccent!7,line width=.76pt,line join=round]
   (-9,5.5)--(-9,-5.7)--(-3,-5.7)--(-.6,-3.3)--(9,-3.3)--(9,5.5)--cycle;
  \draw[intentaccent!80!black,line width=.56pt] (-8.4,-1.7)--(8.4,-1.7);
  \end{scope}}
\newcommand{\mScreen}[2]{%
  \begin{scope}[shift={(#1,#2)}]
  \path[draw=useaccent!85!black,fill=useaccent!5,line width=.76pt,rounded corners=.9pt]
    (-9,-6) rectangle (9,6);
  \draw[useaccent!80!black,line width=.58pt] (-8.5,-2.8)--(8.5,-2.8);
  \draw[useaccent!85!black,line width=.68pt] (-5.8,.2)--(-1.6,.2) (-5.8,2.7)--(4.3,2.7);
  \end{scope}}
\newcommand{\mPen}[2]{%
  \begin{scope}[shift={(#1,#2)}]
  \path[draw=black!83,fill=black!4,line width=.8pt,line join=round]
   (-5.6,5.7)--(-4.4,1.3)--(3.1,-6.2)--(6.1,-3.2)--(-1.5,4.4)--cycle;
  \draw[black!82,line width=.6pt] (1.7,-4.8)--(4.7,-1.8) (-4.2,1.4)--(-1.5,4.1);
  \end{scope}}
\newcommand{\mUpdate}[2]{%
  \begin{scope}[shift={(#1,#2)}]
  \draw[black!81,line width=.86pt,-{Latex[length=2.9pt,width=2.6pt]}]
   (-6,0)..controls(-5.4,-7.3)and(4.9,-7.4)..(6.2,-1.1);
  \draw[black!81,line width=.86pt,-{Latex[length=2.9pt,width=2.6pt]}]
   (6.2,.9)..controls(4.7,7.2)and(-5.1,7.3)..(-6.1,1.9);
  \end{scope}}
\newcommand{\mAdopted}[2]{%
  \begin{scope}[shift={(#1,#2)}]
  \path[draw=black!86,fill=white,line width=.8pt,line join=round]
    (-7,-7)--(3,-7)--(7,-3)--(7,7)--(-7,7)--cycle;
  \draw[black!70,line width=.6pt] (3,-7)--(3,-3)--(7,-3)
   (-4.5,-3)--(.2,-3) (-4.5,-.4)--(3.7,-.4);
  \draw[black!86,line width=.9pt,line join=round] (-1.6,3.2)--(.1,4.7)--(3.7,1.6);
  \end{scope}}
\newcommand{\mLane}[1]{%
\begin{tikzpicture}[x=1pt,y=-1pt,
  pathlab/.style={anchor=north,inner sep=0pt,align=center,font=\fontsize{7.5}{8.25}\selectfont,text=black!94},
  mutelab/.style={anchor=center,inner sep=0pt,align=center,font=\fontsize{7.35}{8.05}\selectfont\itshape,text=black!76},
  connects/.style={line width=.85pt,-{Latex[length=3.55pt,width=3pt]}},
  every node/.style={outer sep=0pt}]
\path[use as bounding box] (0,-1.2) rectangle (175,40);
\ifcase#1\relax
\or%
  \mState{19}{15}\mFolder{112}{15}\mScreen{157}{15}
  \draw[connects,intentaccent!86!black] (31,15)--(100,15);
  \draw[connects,useaccent!85!black] (124,15)--(144,15);
  \node[pathlab] at (19,24.5) {Editable\\plan steps};
  \node[pathlab] at (112,24.5) {Revisit\\project};
  \node[pathlab] at (157,24.5) {Rerun a\\plan step};
\or%
  \mState{33}{16}
  \draw[connects,intentaccent!85!black] (21.5,15)..controls(12,1.3)and(54,0)..(45,15);
  \node[pathlab] at (33,25.5) {Roll back\\intent + draft};
  \node[mutelab] at (139,20) {Cross-task reuse\\not reported};
\or%
  \mPen{21}{14.6}\mState{88}{15}\mScreen{152}{15}
  \draw[connects,black!72] (32,15)--(75,15);
  \draw[connects,useaccent!85!black] (101,15)--(139,15);
  \node[pathlab] at (22,24.5) {User edits\\or resets};
  \node[pathlab] at (88,24.5) {Saved domain\\preference};
  \node[pathlab] at (152,24.5) {Adapt page};
\or%
  \mUpdate{21}{15}\mState{88}{15}\mScreen{152}{15}
  \draw[connects,black!72] (32,15)--(75,15);
  \draw[connects,useaccent!85!black] (101,15)--(139,15);
  \node[pathlab] at (22,24.5) {Agent updates\\from records};
  \node[pathlab] at (88,24.5) {Inferred\\prototype};
  \node[pathlab] at (152,24.5) {Choose action};
\or%
  \mState{24}{15}\mPen{113}{15}\mAdopted{157}{15}
  \draw[connects,black!80,dashed] (37,15)--(102,15);
  \draw[connects,black!80] (125,15)--(146,15);
  \node[pathlab] at (24,24.5) {Students revise\\and vote};
  \node[pathlab] at (113,24.5) {Instructors\\synthesize};
  \node[pathlab] at (157,24.5) {Adopted\\course rule};
\or%
  \mState{15}{15}\mScreen{65}{15}
  \draw[connects,useaccent!85!black] (27,15)--(52,15);
  \node[pathlab] at (15,24.5) {Policy};
  \node[pathlab] at (65,24.5) {Sandbox\\test};
  \node[mutelab] at (140,20) {Production use:\\future work};
\fi
\end{tikzpicture}}
\resizebox{\linewidth}{!}{%
\begin{tikzpicture}[x=1pt,y=-1pt,every node/.style={inner sep=0pt,outer sep=0pt},
  hdr/.style={anchor=west,font=\sffamily\fontsize{8}{9}\selectfont\bfseries,text=black!85},
  basis/.style={anchor=north west,align=left,text width=99pt,font=\fontsize{8.65}{10.55}\selectfont,text=black!95},
  diff/.style={anchor=north west,align=left,text width=129pt,font=\fontsize{8.65}{10.55}\selectfont,text=black!95},
  sysname/.style={anchor=west,font=\fontsize{8.7}{10}\selectfont,text=black!97},
  reach/.style={anchor=west,font=\fontsize{7.45}{8.55}\selectfont,text=black!76},
  edgekey/.style={anchor=center,font=\fontsize{7.2}{8}\selectfont\itshape,text=black!80},
  lane/.style={anchor=west},
  key/.style={anchor=west,font=\fontsize{7.5}{8.25}\selectfont,text=black!90}]
\path[use as bounding box] (0,-1) rectangle (505,315);
\draw[black!80,line width=.7pt] (0,0)--(505,0);
\node[hdr] at (3,9) {Shared starting point};
\node[hdr] at (118,9) {Case / reach};
\node[hdr] at (186,9) {Documented path};
\node[hdr] at (374,9) {What differs?};
\draw[black!63,line width=.45pt] (0,17)--(505,17);

\begin{scope}[shift={(0,19)}]
\fill[black!2] (0,1) rectangle (109,89);
\node[edgekey] at (273,5) {work break};
\draw[black!58,line width=.66pt,densely dotted] (273,11)--(273,86);
\node[basis] at (4,7) {\textbf{Editable instructions}\par\smallskip Both let people edit the instructions that guide the AI's next step.};
\node[sysname] at (118,16.5) {\textbf{Cocoa}~\cite{feng2026cocoa}};
\node[reach] at (118,29.5) {L3\enspace Substrate};
\node[lane] at (186,21) {\mLane{1}};
\draw[black!15,line width=.35pt] (118,44)--(360,44);
\node[sysname] at (118,62.5) {\textbf{IntentFlow}~\cite{kim2026intentflow}};
\node[reach] at (118,75.5) {L2\enspace Session};
\node[lane] at (186,67) {\mLane{2}};
\node[diff] at (374,7) {\textbf{What returns?}\par\smallskip Over seven days, Cocoa users described resuming from earlier steps and results. No event log traces a specific reopened plan. IntentFlow studied one session per task.};
\end{scope}
\draw[black!48,line width=.45pt] (0,110)--(505,110);

\begin{scope}[shift={(0,112)}]
\fill[black!2] (0,1) rectangle (109,89);
\node[basis] at (4,7) {\textbf{Preference memory}\par\smallskip Both retrieve a stored preference that shapes a later interaction.};
\node[sysname] at (118,16.5) {\textbf{ReLay}~\cite{kim2026relay}};
\node[reach] at (118,29.5) {L3\enspace Substrate};
\node[lane] at (186,21) {\mLane{3}};
\draw[black!15,line width=.35pt] (118,44)--(360,44);
\node[sysname] at (118,62.5) {\textbf{HIM-Agent}~\cite{lyu2026personalalign}};
\node[reach] at (118,75.5) {L1\enspace Scaffold};
\node[lane] at (186,67) {\mLane{4}};
\node[diff] at (374,7) {\textbf{Who can correct it?}\par\smallskip ReLay's saved preference can override its inferred mode. Long-term use was not tested in the 90-minute probe. The HIM-Agent paper describes no way for users to correct its prototype.};
\end{scope}
\draw[black!48,line width=.45pt] (0,203)--(505,203);

\begin{scope}[shift={(0,205)}]
\fill[black!2] (0,1) rectangle (109,89);
\node[edgekey] at (278,5) {tool boundary};
\draw[black!58,line width=.66pt,densely dotted] (278,11)--(278,86);
\node[basis] at (4,7) {\textbf{Policy revision}\par\smallskip Both link editable policy text to cases or scenarios and keep earlier versions.};
\node[sysname] at (118,16.5) {\textbf{PolicyCraft}~\cite{kuo2025policycraft}};
\node[reach] at (118,29.5) {L3\enspace Substrate};
\node[lane] at (186,21) {\mLane{5}};
\draw[black!15,line width=.35pt] (118,44)--(360,44);
\node[sysname] at (118,62.5) {\textbf{PolicyPad}~\cite{feng2026policypad}};
\node[reach] at (118,75.5) {L2\enspace Session};
\node[lane] at (186,67) {\mLane{6}};
\node[diff] at (374,7) {\textbf{Who authorizes the rule?}\par\smallskip PolicyCraft reaches L3 before adoption: students return on another day, revise, and vote. Instructors then adopt a new rule. Later enforcement was not observed.};
\end{scope}
\draw[black!70,line width=.65pt] (0,296)--(505,296);
\draw[black!78,line width=.78pt,-{Latex[length=3.55pt,width=3pt]}] (4,306)--(21,306);
\node[key] at (25,306) {Reported link};
\draw[black!65,densely dotted,line width=.7pt] (124,301)--(124,311);
\node[key] at (131,306) {Task or tool boundary};
\draw[black!78,dashed,line width=.8pt,-{Latex[length=3.55pt,width=3pt]}] (276,306)--(295,306);
\node[key] at (300,306) {Translation into a new rule};
\end{tikzpicture}}
\endgroup
\caption{\textbf{Three paired comparisons of later use.} Each case label gives the highest lifecycle reach supported by its published account (Figure~\ref{fig:lifecycle-reaches}), not a rating of the system. The paths show reported mechanisms and observations, not event logs.}
\Description{Each pair shares a feature. Case labels identify the highest reach documented, not a performance score. Cocoa (L3 Substrate) keeps the editable plan in the project document so a later step can be rerun. Users described project checkpoints over seven days, without a trace of a particular reopened plan. IntentFlow (L2 Session) supports rollback of linked intent and draft versions within a task. ReLay (L3 Substrate) exposes a saved domain preference to user editing or reset; later page adaptation can use that preference instead of an inferred mode. Its 90-minute probe does not establish long-term use. HIM-Agent (L1 Scaffold) updates an inferred prototype to choose an action without a documented end-user repair path. PolicyCraft (L3 Substrate) supports student revision and voting across days before instructors synthesize selected policies into a distinct adopted course rule. Enforcement was not observed. PolicyPad (L2 Session) tests policies in a sandbox; production use was left to future work. Dotted vertical lines mark boundaries and a dashed arrow marks translation into a new rule.}
\label{fig:diagnostic-contrasts}
\end{figure*}

Figure~\ref{fig:diagnostic-contrasts} places each illustrative case alongside a system or probe addressing a similar interaction problem. The comparisons identify which relation is supported and what would need to be checked next; they do not rank the systems' overall effectiveness.

\textbf{Editing and return.} \sys{IntentFlow}'s implemented writing probe maintains a versioned intent configuration combining \roleterm{Goal}, \roleterm{Preference}, and \roleterm{Constraint} through \formterm{Named attributes} and a \formterm{Nested structure}~\cite{kim2026intentflow}. Users edit or pin intent, inspect differences, and roll back paired intent--output versions. The system uses the current configuration to generate the draft. Each evaluated task occupied one 90-minute session; cross-task storage, reuse, merging, and adaptation were explicitly left to future work. The documented continuity across actions places the representation at Session. \sys{Cocoa} exposes less history yet documents a project-bound path for a plan to return.

This comparison separates the organization of iterative work from the path by which it resumes. A team developing such a system could add richer version inspection without addressing return, or support reopening without exposing earlier revisions. The appropriate evaluation follows the selected object after a break and identifies how its then-current state participates in work. For an ordered plan, an evaluation could change a step after resumption and examine which earlier intermediate results remain suitable for subsequent steps. The sequence and relations make the maintenance question more specific than whether the shared document can be reopened.

\textbf{Influence and user maintenance.} \sys{HIM-Agent}, proposed and benchmark-evaluated in PersonalAlign, aggregates GUI instructions, trajectories, times, and states into inferred Record Prototypes~\cite{lyu2026personalalign}. We follow one prototype in Preference Intent Memory, with the \roleterm{Preference} role and \formterm{Nested structure}. \sys{HIM-Agent} provides \capterm{Memory operations} by updating it from daily records and retrieving it for a later vague instruction. \sys{HIM-Agent} uses the prototype's center intent and action to select actions, affecting the resulting GUI state. The paper describes retention and later action selection, with no documented end-user path to inspect, correct, remove, or revoke the prototype. The unsupported user-control condition keeps the record at Scaffold.

Like \sys{HIM-Agent}, \sys{ReLay} uses a stored preference to guide later actions. The \sys{ReLay} paper also describes how users can inspect, revise, resave, reset, or override the preference. An audit could check whether the next page reflects an edit and whether the old preference stops shaping later pages after a reset.

\textbf{Policy testing and adoption.} \sys{PolicyPad}'s policy combines \roleterm{Reusable specification} and \roleterm{Constraint}; the policy and scenario suite use \formterm{Named attributes} and an \formterm{Item set}~\cite{feng2026policypad}. \sys{PolicyPad} uses the policy as a system prompt to generate sandbox responses. Its automated heuristic evaluator assesses the policy text, such as its clarity, not the compliance of those responses; experts can override that assessment. Snapshots and comparisons provide traceability. A 15-week formative observation informed the design, and the subsequent system study used 90-minute sessions with 22 experts. Later design sessions and translation to production policy remained future work, leaving the representation at Session.

The contrast with \sys{PolicyCraft} separates maintenance inside a tool from the adoption of a descendant rule. In-tool return, revision, and voting support the lifecycle assignment; institutional adoption is not an additional reach. Following the adopted rule requires identifying what was carried forward, what changed, and the decision that authorizes its new effects.

\subsection{Cross-Case Synthesis}

The published accounts do not establish how often the same representation returns or how well the systems perform relative to one another. Comparing the six cases clarifies three distinctions between the representation of intent and its continuation.

\textbf{Rich editing does not establish return.} The cross-task test asks whether the same representation returns, can still be changed by the user, and affects later work. The maintained unit also makes the question specific: revising an ordered plan concerns its steps and intermediate results, whereas revising a reusable preference concerns which later requests it should influence.

\textbf{Persistent influence does not imply a user-maintenance path.} The analysis must connect the state a person changes to the state subsequently used. An editor for one object does not establish control over an independently maintained plan or memory entry.

\textbf{Testing, continuation, and institutional standing are distinct.} Neither sandbox testing nor preservation of policy content establishes the authority of a new institutional rule. Evidence for one of these relations does not by itself establish the others.

These distinctions give researchers a basis for separating claims that persistence or editability alone would leave ambiguous. They also locate design decisions: what remains maintainable, which later operations use it, and what warrants its continued influence.

\FloatBarrier

\section{Discussion}
\label{sec:design-tradeoffs}

An intent representation can remain available after the task or purpose that motivated it has changed. A saved goal may still be understandable while no longer fitting the next action. Our analysis distinguishes that availability from continued user revision and later effect. We see support for reconsidering earlier commitments as an important part of continuation, including the decision not to use them again.

\subsection{Design Implications}
\label{sec:prospective-uses}
\label{subsec:boundary-context}

\textbf{Intent as a work product.} Artifact development can involve revising the task goal itself. A requirement that seemed useful at the outset may need to be questioned as its consequences become visible in the artifact. The argument structures in \sys{VISAR} and editable goals in \sys{IntentFlow} keep intent available for this ongoing reasoning~\cite{ref_98,kim2026intentflow}. We consider this work worth supporting even when it does not immediately produce another output.

Separating a goal from its current plan makes it possible to revise the proposed steps while retaining the goal. Recording a constraint's rationale makes the reason for imposing it available for review. These possibilities build on reification's treatment of commands as objects of interaction~\cite{beaudouinlafon2000instrumental,riche2025instruments}. More structure also creates work: \sys{ConstitutionMaker} reports difficulty managing interactions among principles as its constitution grows~\cite{ref_62}. The choice is which parts need to be revised separately and which need to remain visible together, without requiring every provisional idea to become a settled instruction.

\textbf{Designing representation and continuation together.} When work resumes, a goal may still apply while its plan needs to change. \sys{Cocoa}'s project-embedded plan and \sys{ReLay}'s separately maintained browsing preferences illustrate different units of maintenance and return~\cite{feng2026cocoa,kim2026relay}. Keeping every detail may preserve useful reasons for earlier decisions while adding material to review. We therefore suggest choosing what remains separately maintainable with its anticipated later uses in mind.

The operation using that representation determines how it can affect later behavior. \sys{ReLay} supplies preferences to a page-adaptation prompt; \sys{PolicyPad} supports inspection of sandbox responses and heuristic assessment of policy text, not automated checking of generated-response compliance~\cite{kim2026relay,feng2026policypad}. These mechanisms differ from checking and blocking a prohibited action. If an interface promises enforcement, its implementation needs a check at the relevant operation and specified handling of violations. The check's accuracy remains an empirical question. Revising a visible requirement can change later behavior only if the relevant operation uses the revised state.

Revision also requires a choice about which related work should change. An approved artifact may remain unchanged while unfinished work adopts a revision. \sys{Semantic Commit} makes changes inspectable through impact analysis and proposed modifications; its study also reports participants choosing to examine conflicts and resolve changes individually despite an available bulk operation~\cite{vaithilingam2025semanticcommit}. We suggest letting users decide which related artifacts receive an update and which remain unchanged. A record of the version used can explain a result, but does not decide which future work should adopt an update. A separately maintained copy needs its own account of use.

\textbf{Authorship and reuse.} An intent representation may contain an interpretation proposed by the system. Treating a task-specific selection as a general preference introduces an additional inference about future intent. Accepting a suggested direction for one draft does not, by itself, tell the system to use that direction for future documents. We consider it important to distinguish the recorded choice from the inferred preference, and to make clear which later uses have actually been accepted.

Shared work adds differences in authority. In \sys{PolicyCraft}, student contributions inform collective policy revision and voting, followed by instructor synthesis into an official course rule~\cite{kuo2025policycraft}. The adopted rule has a new maintainer and institutional standing. Preserving its lineage does not make it the same maintained object or give its contributors identical control. Contributors and those subject to the rule may need a route to question an application even when an authorized maintainer handles revision. Such a route should identify the commitment and use being challenged. Its appropriate form depends on the setting; the cases do not establish universal decision rights.

\textbf{Ending the influence of earlier intent.} An old plan can explain prior decisions without remaining an active instruction. We regard the ability to end its influence as part of successful intent support. \sys{PolicyPad}'s drafting blocks illustrate a separation during authoring: experimental material remains visible while the model ignores it~\cite{feng2026policypad}. A longer-term retirement mechanism could likewise retain a commitment as a record without using it to guide new work. A retired status would have to change the operations that use the commitment, not simply its appearance. Independently maintained descendants may need separate action. Completed actions may also require review or correction; withdrawing their originating commitment does not undo their consequences.

We suggest that interfaces help people trace a result back to the earlier commitment that shaped it and check whether its use was authorized for the current task. For example, if a saved preference for lower-cost options shapes a later product comparison, an interface could link the affected recommendation to that preference and indicate whether approval covered only the original task or later comparisons. The person could inspect this use, revise the preference and repair affected content, or disable future reuse without deleting its history. Designers need to decide which controls to offer and who can use them. How well these controls work in practice remains to be tested.

\subsection{Research Opportunities}
\label{subsec:implications}

The reported designs establish possible continuation paths, but leave open when those paths improve the work and how much effort they require. The following questions concern conditions and comparisons that the corpus does not resolve.

\textbf{When should an interpretation guide later work?} \sys{ChoiceMates} and \sys{Luminate} support exploration before a direction is settled~\cite{park2026choicemates,suh2024luminate}. Retaining every option could turn tentative material into a continuing commitment. We suggest studying how goals and interpretations develop during use, including whether an editable representation can preserve unresolved alternatives. A study could present the same initial interaction under three arrangements: task-local acceptance with no later reuse, explicit endorsement for reuse, or review when the representation is first encountered again. A later activity could vary whether the earlier framing remains useful. We could assess whether users notice how an earlier interpretation shapes the new task, can revise that interpretation, and understand what they originally agreed to. Keeping an alternative unresolved should remain a possible choice, not automatically count as failed intent specification.

\textbf{How should revisions affect related work?} A controlled comparison could intervene after a plan or specification has been formed but before its next use. Retaining an approved snapshot, repairing affected parts, and regenerating a replacement offer different ways to respond. A goal change should be tested separately from a correction to the system's interpretation or a request to alter its strategy. Holding the pre-change state fixed would help locate failures in interpretation, updating, or execution. We would assess both whether the intended revision takes effect and how much still-valid work is preserved, alongside continued influence of obsolete strategies and understanding of the update's scope. A goal change alone does not establish a new task boundary.

Changes in activity may also call for translating intent into a new representation. A project plan might inform a reusable policy, with details removed or new assumptions introduced. The independently maintained policy would be a descendant, not the same object. Comparing continued maintenance of the original with creation of a new object could clarify when each is useful, and what a maintainer needs to inspect about the requirements carried forward.

\textbf{When is continued use worth the maintenance effort?} Sparse documented cross-task paths and uneven traceability leave this value unresolved. Work on path dependence and design fixation suggests reasons why earlier decisions may become difficult to revise~\cite{david1985clio,arthur1994increasing,jansson1991design}. Our corpus does not establish whether a shorter path reflects deliberate stopping, architectural constraints, or reporting omissions.

Longitudinal studies could compare direct reuse, review with history, renewed interpretation, and deliberate expiration. Drawing on earlier work on the costs of maintaining formal representations~\cite{shipman1999formality}, we would measure both the work saved through reuse and the time users spend checking whether earlier intent still applies. We would also track inherited errors and whether users can stop unwanted influence. If users return after retiring a representation, they could reactivate it, create a new one from its history, or express their intent again. These comparisons would treat intentional non-reuse as a valid outcome and help determine when a preserved representation is worth maintaining.

\subsection{Limitations}
\label{subsec:limitations}

Our findings describe implemented designs reported in academic publications, primarily in HCI and AI. The topics covered by our initial sources and those we pursued during expansion may have made some forms of intent representation and continuation more visible than others. The observed distribution of lifecycle reaches therefore describes this corpus rather than the broader population of systems. Systems from other research traditions or interaction settings may reveal distinctions that the vocabulary does not yet capture. Each record receives the highest reach we could establish from the published account. That reach need not reflect the system's typical use, and the account may not describe changes made after publication.

Even when two records meet the same criteria for cross-task use, the time between episodes and the coordination needed to resume work can differ. Lifecycle reach does not measure how often people reuse a representation or how much effort they spend maintaining it. Researchers applying the framework elsewhere should specify what counts as a task boundary in that setting. We have not evaluated whether our design recommendations help independent teams develop human--AI systems, nor have we tested the interaction designs or carried out the comparisons we propose.

\section{Conclusion}

In this paper, we examined how human--AI systems represent intent and support its continuation over time. Our analysis of 241 academic system and interaction-probe records produced seven lifecycle dimensions, four cumulative evidence reaches, and a vocabulary distinguishing semantic roles and structural forms from implemented capabilities. We found a bottleneck at task boundaries. Of the 143 records that met the criteria for use across actions, 14 also documented all three conditions for cross-task use: the same representation returned, users could still revise or withdraw it, and it shaped later work. Six explanatory cases connected these descriptions to evidence of return, user maintenance, later effects, and institutional standing.

\begingroup\interlinepenalty=10000
The framework helps researchers identify which version of an intent representation shaped a later result. For designers, this raises two questions. What authorized the system to use that version for this task? Who can challenge its use, correct the result, or prevent further reuse?
\par\endgroup

\bibliographystyle{ACM-Reference-Format}
\bibliography{references}

\end{document}